\documentclass[a4paper,USenglish,cleveref,autoref]{lipics-v2021}

\usepackage{tikz}
\usetikzlibrary{calc,shapes.misc,shapes.geometric,decorations.pathreplacing,arrows.meta}
\usepackage{booktabs}

\hideLIPIcs

\title{Faster Maximum Clique in Unit Disk Graphs Without the Disk Model}
\titlerunning{Faster Maximum Clique in Unit Disk Graphs Without the Disk Model}

\author{Guilherme D. da Fonseca}{Aix-Marseille Universit\'e and LIS, Marseille, France \and \url{https://pageperso.lis-lab.fr/guilherme.fonseca/}}{guilherme.fonseca@lis-lab.fr}{https://orcid.org/0000-0002-9807-028X}{}
\author{Celina M. H. de Figueiredo}{COPPE, Universidade Federal do Rio de Janeiro, Brazil \and \url{https://pesc.coppe.ufrj.br/~celina/}}{celina@cos.ufrj.br}{https://orcid.org/0000-0002-6393-0876}{}
\author{Vin\'icius G. Pereira de S\'a}{Instituto de Computa\c{c}\~ao, Universidade Federal do Rio de Janeiro, Brazil \and \url{http://vigusmao.github.io}}{vigusmao@ic.ufrj.br}{https://orcid.org/0000-0002-4925-9609}{}
\authorrunning{G. D. da Fonseca, C. M. H. de Figueiredo, and V. G. P. de S\'a}

\Copyright{Guilherme D. da Fonseca, Celina M. H. de Figueiredo, and Vin\'icius Gusm\~ao Pereira de S\'a}



\newcommand{\cG}{\overline{G}}
\newcommand{\eps}{\varepsilon}
\newcommand{\R}{\mathbb{R}}
\DeclareMathOperator{\runs}{runs}
\newcommand{\symdiff}{\mathbin{\triangle}}
\newcommand{\Lft}{\mathrm{Left}}
\newcommand{\Rgt}{\mathrm{Right}}
\newcommand{\Out}{\mathrm{Out}}
\newcommand{\Conf}{\mathrm{Conf}}
\newcommand{\lt}{^{\mathrm{L}}}
\newcommand{\rt}{^{\mathrm{R}}}

\begin{document}
\nolinenumbers

\maketitle

\begin{abstract}
A unit disk graph (UDG) is the intersection graph of a set of $n$ unit disks in the plane.
When the disk model is given, a maximum clique can be computed in polynomial time, as shown in 1990, and a series of improvements has brought the running time down to $O(n^{7/3+o(1)})$ in 2025.
Without the model the problem is subtler: recognizing UDGs is $\exists\R$-complete, so a model cannot be computed efficiently.
Nevertheless, in 2001, Raghavan and Spinrad gave a \emph{robust} polynomial-time algorithm that receives only the graph, and either returns a maximum clique or correctly reports that the input is not a UDG.
A direct implementation takes $O(n^5)$ time, and off-the-shelf data structures only reduce it to $O(n^{4+o(1)})$.
In this paper, we give two robust algorithms that receive only the graph: a deterministic one that takes $O(n^{3+o(1)})$ time and a Monte Carlo one that takes $O(n^{7/3+o(1)})$ expected time on UDGs; even when the model is given, no faster algorithm is known.
\end{abstract}

\section{Introduction}

A graph $G=(V,E)$ is a \emph{unit disk graph} (UDG) if there is a map $p\colon V\to\R^2$ such that $uv\in E$ if and only if $\|p(u)-p(v)\|\le 1$; equivalently, $G$ is the intersection graph of disks of unit diameter centered at the points $p(v)$.
Throughout, $n=|V|$, $m=|E|$, $\Delta$ is the maximum degree, and $\omega$ is the clique number of~$G$.

Maximum clique is NP-hard in general graphs but polynomial in UDGs.
Clark, Colbourn, and Johnson~\cite{ClarkCJ90} observed that if $u,v$ is a farthest pair of a clique $K$ and $d=\|p(u)-p(v)\|$, then $K$ lies in the \emph{lens} $D(p(u),d)\cap D(p(v),d)$, where $D(x,r)$ is the closed disk of radius~$r$ centered at~$x$.
The line through $p(u)$ and $p(v)$ cuts the lens into two halves of diameter at most $d\le1$, so the vertices in the lens induce a \emph{co-bipartite} graph (a graph whose vertex set is the union of two cliques).
A maximum clique of a co-bipartite graph can be found with one maximum matching computation.
Trying all $O(n^2)$ pairs gives an $O(n^{4.5})$ algorithm.
This was improved to $O(n^3\log n)$ by Eppstein and Erickson~\cite[proof of Lemma~5.6]{EppsteinE94} (Breu~\cite{Breu96} gave $O(n^{3.5}\log n)$), to $O(n^{2.5}\log n)$ by Espenant, Keil, and Mondal~\cite{EspenantKM26}, and to $O(n^{7/3+o(1)})$ by Chan, as reported by Keil and Mondal~\cite{KeilM25}.
Tkachenko and Wang~\cite{TkachenkoW26} gave the output-sensitive bound $O(n\log n+n\omega^{4/3+o(1)})$, and a near-linear $(1-\eps)$-approximation is known~\cite{GaoGGMSSZ25}.
All of these algorithms rely on the coordinates.

\subparagraph*{Without a Disk Model.}
In many applications only the graph is available~\cite{PemmarajuP11}.
Computing a model is not viable: practical methods handle only small graphs or give no guarantee~\cite{FonsecaSMF15,RaoRPSS03,ShangRZF03}, polynomial-time \emph{virtual coordinates}~\cite{MoscibrodaOWW04} have edges up to $O(\log^3 n)$ times longer than the shortest non-edge~\cite{PemmarajuP11}, and getting this ratio near~$1$ is NP-hard~\cite{KuhnMW04}.
Indeed, recognizing UDGs is NP-hard~\cite{BreuK98}, even $\exists\R$-complete~\cite{KangM12}, and some UDGs need coordinates with exponentially many bits~\cite{McDiarmidM13}.
Raghavan and Spinrad~\cite{RaghavanS03} showed that maximum clique is nevertheless polynomial: they replaced the geometric lens by a purely combinatorial object, a \emph{co-bipartite neighborhood edge elimination ordering} (CNEEO), proved that every UDG has one, and showed that one can be found greedily.
Their algorithm is \emph{robust}: on every input graph it either returns a maximum clique or correctly reports that the graph is not a UDG.
The CNEEO technique has since been extended to other classes~\cite{BonnetGM20,Grelier22,JiamjitrakL17}.
No explicit running time is stated in~\cite{RaghavanS03}; Oh and Oh~\cite[full version, Lemma~9]{OhO23} obtained $O(m^3+mn^{2.5}) = O(n^6)$.
A direct implementation takes $O(m+n\omega^4)=O(n^5)$ time: deleting an edge only affects the adjacent edges, so $O(m\Delta)$ co-bipartiteness tests suffice, each in $O(\Delta^2)$ time.
These tests dominate the matchings, and $\Delta=O(\omega)$ by \cref{thm:approx}.
Dynamic bipartiteness~\cite{HenzingerK99,HolmLT01} and almost-linear maximum flow~\cite{ChenKLPGS25,vdBrandCKLPGSS23} improve this to $O((m+n\omega^3)\cdot n^{o(1)})=O(n^{4+o(1)})$.
The graph-only constant-factor approximations we know of are this exact algorithm and the partition of a neighborhood in a UDG into $10$ cliques of~\cite[Lemma~6]{PemmarajuP11}, which may try all sequences of $5$ edges of the neighborhood; neither takes linear time.

\subparagraph*{Our Results.}
We give two robust graph-only algorithms for maximum clique.
The first is deterministic and takes $O((m+n\omega^2)\cdot n^{o(1)})=O(n^{3+o(1)})$ time (\cref{thm:det}).
The second is Monte Carlo (\cref{thm:sample}) and robust in the following sense: its reports that $G$ is not a UDG are correct and, on every input, it returns a non-maximum clique with probability at most $n^{-\lambda}$ for any constant $\lambda\ge1$; it takes $O(n^{3+o(1)})$ time on every input, and on UDGs its expected time is $O(n\omega^{4/3}\cdot n^{o(1)})=O(n^{7/3+o(1)})$.
\Cref{tab:results} compares these bounds with previous work.
Our randomized bound matches, up to the factor $n^{o(1)}$, the best known bounds with the model.
We also give a new deterministic linear-time robust $25$-approximation (\cref{thm:approx}), which makes our deterministic bounds hold for every input.

\begin{table}[t]
\centering
\caption{Running time of maximum clique algorithms for UDGs.}
\label{tab:results}
\begin{tabular}{@{}llll@{}}
\toprule
Input & Running time & Year & Reference \\
\midrule
disks & $O(n^{4.5})$ & 1990 & \cite{ClarkCJ90} \\
disks & $O(n^{3.5}\log n)$ & 1996 & \cite{Breu96} \\
disks & $O(n^{3}\log n)$ & 1994 & \cite{EppsteinE94} \\
disks & $O(n^{2.5}\log n)$ & 2023 & \cite{EspenantKM26} \\
disks & $O(n^{7/3+o(1)})$ & 2025 & Chan, see~\cite{KeilM25} \\
disks & $O(n\log n+n\omega^{4/3+o(1)})=O(n^{7/3+o(1)})$ & 2025 & \cite{TkachenkoW26} \\
\midrule
graph & $O((m+n\omega^3)\cdot n^{o(1)})=O(n^{4+o(1)})$ & 2001 & \cite{RaghavanS03} \\
graph & $O((m+n\omega^{2})\cdot n^{o(1)})=O(n^{3+o(1)})$ & new & \cref{thm:det} \\
graph & $O(n\omega^{4/3}\cdot n^{o(1)})=O(n^{7/3+o(1)})$ & new, randomized & \cref{thm:sample} \\
\bottomrule
\end{tabular}
\end{table}

\subparagraph*{Organization.}
\Cref{sec:prelim} presents the linear-time $25$-approximation, which both the deterministic and the Monte Carlo algorithms apply first.
Then both algorithms repeatedly fix a vertex $c$, the \emph{anchor}, and look for a largest clique containing~$c$.
\Cref{sec:star} shows how to remove the neighbors of $c$ one at a time, in an order found from the graph alone, so that each removal leaves a co-bipartite clique problem.
\Cref{sec:network} solves these problems on a compact model of the non-edges among the neighbors of~$c$, called a \emph{non-adjacency network}, so that the time spent at an anchor depends on its size.
The two algorithms keep the networks small and the problems few in different ways.
The deterministic algorithm (\cref{sec:det}) visits the anchors along a spanning tree that joins vertices with similar neighborhoods, so that each anchor needs few problems and has a small network.
The Monte Carlo algorithm (\cref{sec:sample}, which does not depend on \cref{sec:det}) tries few random anchors and groups the neighbors of each anchor into classes with similar neighborhoods using a small random sample.
Its analysis lifts unit disks to halfspaces in~$\R^3$ and bounds the size of the networks with Matou\v{s}ek's shallow partition theorem~\cite{Matousek92}.

\subparagraph*{Related Work.}
Orders in which every set of a set system of bounded VC-dimension is a union of few intervals go back to Chazelle and Welzl's spanning trees with low crossing number~\cite{ChazelleW89}.
Representing neighborhoods by intervals of such an order has been used to compute diameters and eccentricities in subquadratic time, for graphs of bounded distance VC-dimension and for geometric intersection graphs such as UDGs~\cite{DucoffeHV22,DurajKP24,ChanCGKLZ25}.
The orders of~\cite{DurajKP24}, like ours, bound the number of intervals on average, but come from sampled spanning trees.
Björklund and Lingas~\cite{BjorklundL01} used Hamming minimum spanning trees of the rows of a matrix to speed up Boolean matrix multiplication, and Anand, van den Brand, and McCarty~\cite{AnandBM25} bounded the weight of such trees for matrices of bounded VC-dimension.
Compressing a graph to speed up matching and flow is classical: Feder and Motwani~\cite{FederM95} use biclique partitions, matchings in geometric intersection graphs exploit geometry~\cite{BonnetCM23}, and Chan's geometric algorithm combines a biclique cover with maximum flow.

\section{Preliminaries}\label{sec:prelim}

All graphs are simple.
For $v\in V$, $N(v)$ is the set of neighbors of $v$, $\deg(v)=|N(v)|$, and $N[v]=N(v)\cup\{v\}$.
For $X\subseteq V$, $G[X]$ is the induced subgraph and $\cG$ the complement of $G$.
A graph is \emph{co-bipartite} if its complement is bipartite, that is, if its vertex set is the union of two cliques; this property is hereditary.
For points $x,y\in\R^2$, $\|xy\|=\|x-y\|$ is their Euclidean distance, and $D(x,r)$ denotes the closed disk of radius $r$ centered at $x$.
We write $A\symdiff B=(A\setminus B)\cup(B\setminus A)$ for the symmetric difference.
The notation $\tilde O(\cdot)$ hides polylogarithmic factors.
From the input adjacency lists, we build an adjacency matrix in $O(n+m)$ time by constant-time array initialization~\cite{AhoHU74}.

Suppose that a deterministic robust algorithm stays within a time bound $\phi$ on UDGs, a function of the input computable in $O(\phi)$ time.
Then we can stop it after $\phi$ steps, and stopping it proves that the input is not a UDG.
Hence a time bound of our deterministic algorithm on UDGs in terms of $n$ and the degrees holds for any input.
On UDGs, a degree bound gives one in terms of $\omega$, since $\Delta<6\omega$~\cite[Lemma~3.4]{MaratheBHRR95}.
A bound in terms of $\omega$ holds for any input with an additional $O(n+m)$ term, by first running the algorithm of \cref{thm:approx}.

\begin{theorem}\label{thm:approx}
There is a deterministic $O(n+m)$-time algorithm that, given a graph $G$, returns a clique of size at least $(\Delta+1)/25\ge\omega/25$ or correctly reports that $G$ is not a UDG.
\end{theorem}
Every graph satisfies $\omega\le\Delta+1$, so a clique of size $\Omega(\Delta)$ is a constant-factor approximation, whether or not the graph is a UDG.
We find such a clique in linear time, from the graph alone, by partitioning a vertex neighborhood into a constant number of cliques.

\begin{lemma}\label{lem:nonadj}
If $G$ is a UDG and $a,b\in V$ are distinct and not adjacent, then $G[N(a)\cap N(b)]$ is co-bipartite.
\end{lemma}
\begin{proof}
Since a shortest odd cycle in the complement of $G[N(a)\cap N(b)]$ is induced, this is a reformulation of the theorem~\cite[Theorem~6]{AtminasZ18} that the complement of $K_2+C_{2k+1}$ is not a UDG for $k\ge1$.
It also has a direct geometric proof.
Fix a model $p$, and let $a'$ be the point of the segment from $p(a)$ to $p(b)$ at distance $1$ from $p(b)$, which exists since $\|p(a)p(b)\|>1$.
By convexity, $p(N(a)\cap N(b))$ lies in the lens $D(a',1)\cap D(p(b),1)$, which the line through $a'$ and $p(b)$ cuts into two halves of diameter at most~$1$~\cite{ClarkCJ90}.
Assigning the vertices mapped to this line to either side splits $N(a)\cap N(b)$ into two cliques.
\end{proof}

Let $v$ be a vertex of degree $\Delta$, and let $X=N(v)$.
For an independent set $I\subseteq X$ and $i\in I$, the \emph{private set} of $i$ is
\[
P_i=\{x\in X:N[x]\cap I=\{i\}\},
\]
that is, $i$ together with the vertices of $X$ whose only neighbor in $I$ is $i$.

Intuitively, the algorithm partitions $X$ into few cliques, using a maximal independent set $I$ of $G[X]$.
On a UDG, $I$ has at most $5$ vertices.
Every vertex of $X$ is in $I$ or adjacent to a vertex of $I$, by maximality.
A vertex adjacent to only one vertex $i\in I$, or equal to $i$, lies in the private set $P_i$.
Every other vertex is a common neighbor of two vertices $i,j\in I$, which are not adjacent, so on a UDG these vertices induce a co-bipartite graph by \cref{lem:nonadj}, which splits into two cliques.
If a private set $P_i$ is not a clique, then it has two non-adjacent vertices, which can replace $i$ in $I$; this makes $I$ larger, so it happens at most $5$ times.

\subparagraph*{The Algorithm.}
\begin{enumerate}
\item If $\Delta=0$, return $\{v\}$.
If $72m<\Delta^2$, report that $G$ is not a UDG.
\item Compute greedily a maximal independent set $I$ of $G[X]$.
\item If $|I|\ge6$, report that $G$ is not a UDG.
If some private set $P_i$ contains two non-adjacent vertices $x$ and $y$, replace $i$ by $x$ and $y$ in $I$, extend $I$ greedily to a maximal independent set of $G[X]$, and repeat this step.
\item Assign each vertex $x\in X$ that lies in no private set to a pair $\{i,j\}$ of distinct vertices of $I$ adjacent to~$x$.
Let the \emph{bucket} $B_{ij}$ be the set of vertices assigned to $\{i,j\}$.
\item For each bucket $B_{ij}$, try to $2$-color the complement of $G[B_{ij}]$.
If this fails, report that $G$ is not a UDG.
Otherwise the two color classes of $B_{ij}$ are cliques.
\item Return the largest of the private sets and of the color classes, together with~$v$.
\end{enumerate}

\begin{proof}[Proof of \cref{thm:approx}]
\emph{Exchanges.}
In step~3, neither $x$ nor $y$ is $i$, since they are not adjacent and every vertex of $P_i\setminus\{i\}$ is adjacent to~$i$.
So $x$ and $y$ are adjacent to $i$ and to no other vertex of $I$, and $(I\setminus\{i\})\cup\{x,y\}$ is an independent set larger than~$I$.
Hence $|I|$ grows at each exchange, so step~3 makes at most $5$ exchanges and ends with $|I|\le5$ or with a report.
When step~3 ends without a report, $I$ is a maximal independent set of $G[X]$ and every private set is a clique.
By maximality, $N[x]\cap I\ne\emptyset$ for every $x\in X$.
If $x$ lies in no private set, then $x\notin I$, since $i\in P_i$ for every $i\in I$, so $x$ is adjacent to two distinct vertices $i,j\in I$.
Hence step~4 is well defined, and every bucket $B_{ij}$ is contained in $N(i)\cap N(j)$, where $i$ and $j$ are distinct and not adjacent.

\emph{Reports.}
Let $G$ be a UDG with model $p$.
It is well known that a UDG has no induced $K_{1,6}$~\cite[Lemma~3.2]{MaratheBHRR95}, that is, $X$ has no $6$ pairwise non-adjacent vertices.
Indeed, among six vertices of $X$, either one is mapped to $p(v)$, or two of them form an angle of at most $\pi/3$ at $p(v)$, and then their distance is at most the larger of their distances to $p(v)$.
In both cases two of the six vertices are adjacent, so step~3 does not report.
The six half-open sectors of angle $\pi/3$ around $p(v)$ partition $X$ into cliques, with vertices mapped to $p(v)$ placed in any sector, so $X$ contains a clique $C$ of size at least $\Delta/6$, and $C\cup\{v\}$ has at least $\Delta^2/72$ edges.
So step~1 does not report.
Each $G[B_{ij}]$ is co-bipartite by \cref{lem:nonadj}, since co-bipartiteness is hereditary, so step~5 does not report.
Hence every report is correct.

\emph{Approximation factor.}
If the algorithm returns, then $X$ is partitioned into at most $|I|$ private sets and at most $2\binom{|I|}2$ color classes, all of them cliques, that is, into at most $|I|^2\le25$ cliques.
The largest has at least $\Delta/25$ vertices, and together with $v$ it gives a clique of size at least $\Delta/25+1\ge(\Delta+1)/25\ge\omega/25$, since $\omega\le\Delta+1$.

\emph{Running time.}
Finding $v$ takes $O(n+m)$ time, and after step~1 we build an adjacency matrix of $G[X]$ in $O(\Delta^2+m)$ time.
Step~2 and each round of step~3 take $O(\Delta^2)$ time: a greedy maximal independent set, the sets $N[x]\cap I$ for all $x\in X$, which give the private sets, and the test of whether the private sets are cliques.
There are at most $6$ rounds.
Step~4 takes $O(\Delta)$ time, and step~5 takes $O(\sum|B_{ij}|^2)=O(\Delta^2)$ time.
The total is $O(n+m+\Delta^2)=O(n+m)$, since the algorithm continues after step~1 only if $\Delta^2\le72m$.
\end{proof}

The \emph{primal shatter function} of a family $\mathcal{F}$ of subsets of a set $Y$ maps $j$ to the maximum number of distinct sets $F\cap Y'$, $F\in\mathcal{F}$, over all $Y'\subseteq Y$ with $|Y'|=j$.
If $G$ is a UDG with model $p$, the sets $N[u]\cap Y$ are traces of closed unit disks.
For any $j$ points, the trace of the disk $D(z,1)$ on them depends only on which face, edge, or vertex of the arrangement of the unit circles centered at the $j$ points contains~$z$, so the family $\{N[u]\cap Y:u\in V\}$ has primal shatter function $O(j^2)$, and so do the traces of the complements of unit disks.
For a graph $\Gamma$ with edge weights, let $w(\Gamma)$ denote its total weight.
The proof of the next lemma uses the packing lemma of Haussler~\cite{Haussler95}, in the form of~\cite[Lemma~5.14]{Matousek99}.

\begin{lemma}\label{lem:packing}
Let $\mathcal{F}\subseteq2^Y$ with $|Y|=M$ have primal shatter function $O(j^2)$.
Let $T$ be a minimum spanning forest of a graph $\Gamma$ with edge weights, and let $A\subseteq V(\Gamma)$ be the union of $h$ cliques of $\Gamma$.
If each $v\in A$ is labeled by a set $F_v\in\mathcal{F}$ and each edge $uv$ of $\Gamma[A]$ has weight $|F_u\symdiff F_v|$, then the edges of $T$ with both endpoints in $A$ have total weight $O(h(|A|+M\sqrt{|A|}))$.
\end{lemma}
\begin{proof}
By the packing lemma of Haussler~\cite{Haussler95}, in the form for set systems with polynomially bounded shatter functions~\cite[Lemma~5.14]{Matousek99}, there is a constant $\beta$ such that every subfamily of $\mathcal{F}$ whose members are pairwise at symmetric difference more than $\theta\ge1$ has at most $\max(1,\beta(M/\theta)^2)$ members.
Now fix $\theta\ge0$, let $T_\theta$ be the set of edges of $T$ inside $A$ of weight more than $\theta$, and let $\Gamma_\theta$ be the graph on $A$ formed by the edges of $\Gamma[A]$ of weight at most~$\theta$.
If some $e\in T_\theta$ lay on a cycle of $T_\theta\cup E(\Gamma_\theta)$, the cycle would cross the cut defined by $T-e$ at an edge $f\ne e$, which is not in $T$ and hence lies in $\Gamma_\theta$, so replacing $e$ by $f$ would make $T$ lighter.
So $T_\theta$ is a forest on the components of $\Gamma_\theta$, and $|T_\theta|$ is less than their number.
Within one of the $h$ cliques, vertices in distinct components have labels pairwise more than $\theta$ apart, so by this bound there are at most $h\min(|A|,\max(1,\beta(M/\theta)^2))$ components.
The weights are at most $M$, so $T_\theta=\emptyset$ for $\theta\ge M$, and for $1\le\theta<M$ the maximum is $\beta M^2/\theta^2$ if $\beta\ge1$, which we may assume.
Hence
\[
\sum_{e\in T_0}w(e)=\int_0^M|T_\theta|\,d\theta
\le h|A|+h\int_1^\infty\min\Bigl(|A|,\frac{\beta M^2}{\theta^2}\Bigr)d\theta
=O\bigl(h(|A|+M\sqrt{|A|})\bigr).\qedhere
\]
\end{proof}

For $h=1$ and $\Gamma$ complete, similar bounds, stated in terms of the VC-dimension or with polylogarithmic factors, are known~\cite[full version, Theorem~3.7]{AnandBM25}, \cite[Lemma~13]{DurajKP24}, \cite[Lemma~2.10]{ChanCGKLZ25}, and go back to~\cite{ChazelleW89}.
We need it for a union of cliques in an arbitrary graph~$\Gamma$.

Let $\pi$ be an ordering of a set $B$.
For $F\subseteq B$, a \emph{run} of $F$ is a maximal set of elements of $F$ that are consecutive in~$\pi$, and $\runs_\pi(F)$ is the number of runs.
The next lemmas bound the number of runs by the ordering length, and the length by the weight of a spanning tree.

\begin{lemma}\label{lem:runs}
Let $\pi=(u_1,\dots,u_k)$ be an ordering of a set $B$, let $(F_y)_{y\in Y}$ be subsets of $B$, and let $F^*_u=\{y\in Y:u\in F_y\}$ for $u\in B$.
Then $\sum_{y\in Y}\runs_\pi(F_y)\le|Y|+L$, where $L=\sum_{i=1}^{k-1}|F^*_{u_i}\symdiff F^*_{u_{i+1}}|$ is the \emph{length} of~$\pi$.
\end{lemma}
\begin{proof}
A run of $F_y$ either starts at $u_1$ or starts at some $u_{i+1}$ with $u_i\notin F_y$, so $\runs_\pi(F_y)$ is at most $1$ plus the number of indices $i$ with $|\{u_i,u_{i+1}\}\cap F_y|=1$, that is, with $y\in F^*_{u_i}\symdiff F^*_{u_{i+1}}$.
Summing over $y\in Y$ gives the claim.
\end{proof}

\begin{lemma}\label{lem:preorder}
Let $T$ be a forest on a set $W$ with a pseudometric $d$, and let $u_1,\dots,u_k$ be distinct vertices of one tree of $T$, in the order of a depth-first preorder of $T$.
Then $\sum_{i=1}^{k-1}d(u_i,u_{i+1})\le2\sum_{vw\in T}d(v,w)$.
\end{lemma}
\begin{proof}
We shortcut an Euler tour, as in~\cite[proof of Lemma~13]{DurajKP24}.
The walk in $T$ from $u_i$ to $u_{i+1}$ along an Euler tour of their tree is a segment of the tour, these segments are disjoint, and the tour traverses every edge twice.
The claim follows from the triangle inequality.
\end{proof}

\section{Star Orderings}\label{sec:star}

To find a largest clique containing a vertex $c$, imagine removing the neighbors of $c$ one by one, farthest first.
When $q$ is removed, the remaining neighbors of $c$ adjacent to $q$ lie in a lens, as in~\cite{ClarkCJ90}, so they induce a co-bipartite graph, and one matching finds a largest clique formed by $c$, $q$, and some of them.
We show that a greedy peeling finds such an order from the graph alone or certifies that $G$ is not a UDG, and that, for every vertex $u$, the neighbors of $c$ not adjacent to $u$ can be removed first, by sliding a unit disk from $c$ to~$u$.

The co-bipartite graphs of this section all come from one geometric fact: the neighbors of $z$ inside a unit disk whose boundary passes through $p(z)$ lie in a lens.

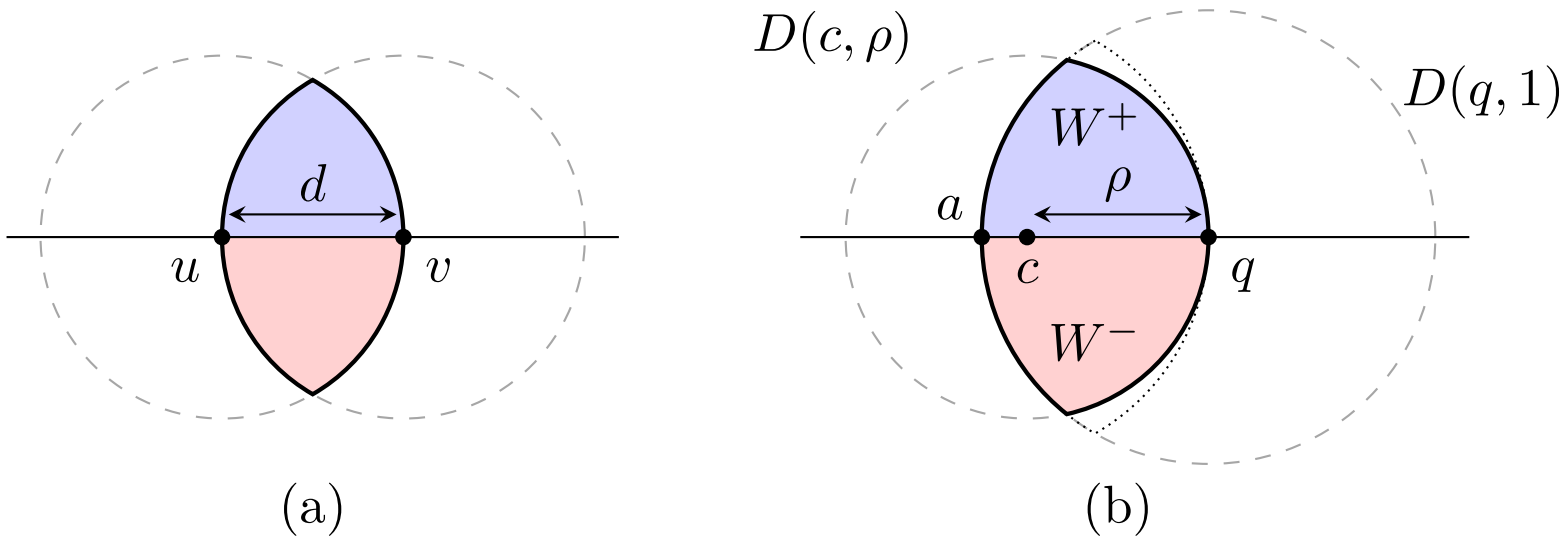
\begin{figure}[t]
\centering
\begin{tikzpicture}[scale=1.5,
  dot/.style={circle,fill,inner sep=1.1pt}]
\begin{scope}
\def\d{0.8}
\draw[gray!70,dashed] (0,0) circle (\d);
\draw[gray!70,dashed] (\d,0) circle (\d);
\fill[blue!18] (0,0) arc[start angle=180,end angle=120,radius=\d]
  arc[start angle=60,end angle=0,radius=\d] -- cycle;
\fill[red!18] (0,0) arc[start angle=180,end angle=240,radius=\d]
  arc[start angle=-60,end angle=0,radius=\d] -- cycle;
\draw[thick] (0,0) arc[start angle=180,end angle=120,radius=\d]
  arc[start angle=60,end angle=-60,radius=\d]
  arc[start angle=240,end angle=180,radius=\d];
\draw (-0.95,0) -- (1.75,0);
\draw[<->,>=stealth] (0.03,0.1) -- (\d-0.03,0.1) node[midway,above=-1pt] {$d$};
\node[dot,label={[label distance=-1pt]below left:$u$}] at (0,0) {};
\node[dot,label={[label distance=-1pt]below right:$v$}] at (\d,0) {};
\node[below] at (0.4,-1.0) {(a)};
\end{scope}
\begin{scope}[shift={(3.55,0)}]
\def\r{0.8}
\draw[gray!70,dashed] (0,0) circle (\r);
\draw[gray!70,dashed] (\r,0) circle (1);
\fill[blue!18] (\r-1,0) arc[start angle=180,end angle=128.68,radius=1]
  arc[start angle=77.36,end angle=0,radius=\r] -- cycle;
\fill[red!18] (\r-1,0) arc[start angle=180,end angle=231.32,radius=1]
  arc[start angle=-77.36,end angle=0,radius=\r] -- cycle;
\draw[thick] (\r-1,0) arc[start angle=180,end angle=128.68,radius=1]
  arc[start angle=77.36,end angle=-77.36,radius=\r]
  arc[start angle=231.32,end angle=180,radius=1];
\draw[densely dotted] (\r-0.5,0.866) arc[start angle=120,end angle=240,radius=1]
  arc[start angle=-60,end angle=60,radius=1];
\draw (-1.0,0) -- (1.95,0);
\draw[<->,>=stealth] (0.03,0.1) -- (\r-0.03,0.1) node[midway,above=-1pt] {$\rho$};
\node at (0.3,0.5) {$W^+$};
\node at (0.3,-0.45) {$W^-$};
\node[above left] at (-0.42,0.68) {$D(c,\rho)$};
\node[right] at (1.57,0.64) {$D(q,1)$};
\node[dot,label={[label distance=-1pt]below:$c$}] at (0,0) {};
\node[dot,label={[label distance=-1pt]below right:$q$}] at (\r,0) {};
\node[dot,label={[label distance=-2pt]above left:$a$}] at (\r-1,0) {};
\node[below] at (0.4,-1.0) {(b)};
\end{scope}
\end{tikzpicture}
\caption{(a) The lens~\cite{ClarkCJ90} for $d=\|uv\|$; each half has diameter at most~$d$.
(b) The proof of \cref{lem:udg-cbso} for $\rho=\|cq\|=0.8$: the halves $W^+$ and $W^-$ of $D(c,\rho)\cap D(q,1)$ lie in the halves of the lens of $q$ and $a$ (dotted).}
\label{fig:lens}
\end{figure}

\begin{lemma}\label{lem:geom}
Let $G$ be a UDG with model $p$, let $J\subseteq V$, and let $z\in V$.
If $p(J)\subseteq D(a,1)$ for a point $a$ with $\|a\,p(z)\|=1$, then $G[N(z)\cap J]$ is co-bipartite.
\end{lemma}
\begin{proof}
The set $p(N(z)\cap J)$ lies in the lens $D(a,1)\cap D(p(z),1)$, which the line through $a$ and $p(z)$ cuts into two halves of diameter at most~$1$~\cite{ClarkCJ90}; see \cref{fig:lens}(a).
Assigning the vertices mapped to the line through $a$ and $p(z)$ to either side splits $N(z)\cap J$ into two cliques.
\end{proof}

We now define the orderings in which the neighbors of a vertex are removed, show that every UDG has one at every vertex, and show how to find them from the graph alone.

\begin{definition}\label{def:cbso}
Let $c\in V$ and let $\sigma=(q_1,\dots,q_s)$ be an ordering of $N(c)$, so $s=\deg(c)$.
For each $i$, let $S_i^\sigma=N(q_i)\cap\{q_{i+1},\dots,q_s\}$.
The ordering $\sigma$ is a \emph{co-bipartite star ordering} (CBSO) at $c$ if $G[S_i^\sigma]$ is co-bipartite for every~$i$.
\end{definition}

Equivalently, $S_i^\sigma$ is the common neighborhood of $c$ and $q_i$ after the edges $cq_1,\dots,cq_{i-1}$ have been removed, so a CBSO is the CNEEO condition~\cite{RaghavanS03} imposed only on the edges at~$c$.

\begin{figure}[t]
\centering
\begin{tikzpicture}[scale=1.75,
  removed/.style={cross out,draw=gray,thick,inner sep=1.3pt},
  notadj/.style={circle,draw,fill=white,inner sep=1.15pt},
  Sup/.style={circle,fill=blue!70!black,inner sep=1.25pt},
  Sdown/.style={rectangle,fill=red!70!black,inner sep=1.35pt}]
\def\r{0.72}
\fill[blue!14] (\r-1,0) arc[start angle=180,end angle=133.98,radius=1]
  arc[start angle=87.97,end angle=0,radius=\r] -- cycle;
\fill[red!14] (\r-1,0) arc[start angle=180,end angle=226.02,radius=1]
  arc[start angle=-87.97,end angle=0,radius=\r] -- cycle;
\draw[gray!70,dashed] (0,0) circle (1);
\draw[gray!70,densely dotted] (0,0) circle (\r);
\begin{scope}
\clip (-1.15,-1.1) rectangle (2.0,1.1);
\draw[gray!70,dashed] (\r,0) circle (1);
\end{scope}
\draw[gray] (-1.1,0) -- (1.95,0);
\node[removed] at (0.545,0.778) {};
\node[removed] at (-0.579,0.689) {};
\node[removed] at (-0.546,-0.651) {};
\node[removed] at (0.485,-0.840) {};
\node[removed] at (0.000,0.800) {};
\node[removed] at (0.867,-0.153) {};
\node[notadj] at (-0.600,0.000) {};
\node[notadj] at (-0.275,0.476) {};
\node[notadj] at (-0.262,-0.562) {};
\node[Sup] at (0.345,0.289) {};
\node[Sdown] at (0.225,-0.268) {};
\node[Sdown] at (0.383,-0.321) {};
\node[Sup] at (0.052,0.295) {};
\node[Sup] at (0.638,0.171) {};
\node[Sdown] at (-0.197,-0.035) {};
\node[Sup] at (0.129,0.483) {};
\node[Sdown] at (0.616,-0.287) {};
\draw[<->,>=stealth] (0.03,-0.09) -- (\r-0.03,-0.09) node[midway,below=-1.5pt] {$\rho_i$};
\node[rectangle,draw,fill=white,inner sep=1.6pt,label={[label distance=-3.5pt]above left:$c$}] at (0,0) {};
\node[star,star points=5,fill=black,inner sep=1.2pt,label={[label distance=-2pt]above right:$q_i$}] at (\r,0) {};
\node[gray!50!black] at (-0.9,0.95) {$D(c,1)$};
\node[gray!50!black] at (1.68,0.92) {$D(q_i,1)$};
\draw[gray!50!black,thin] (-0.84,-0.86) -- (-0.617,-0.371);
\node[gray!50!black,below left=-2pt] at (-0.84,-0.86) {$D(c,\rho_i)$};
\node[below] at (0.36,-1.12) {(a)};
\begin{scope}[shift={(3.75,0)},
  dot/.style={circle,fill,inner sep=1.1pt},
  inu/.style={circle,fill,inner sep=1.1pt},
  outu/.style={circle,draw,fill=white,inner sep=1.05pt}]
\def\ax{0.487}
\fill[blue!18] (\ax,0) arc[start angle=20.49,end angle=80.49,radius=1]
  arc[start angle=140.49,end angle=200.49,radius=1] -- cycle;
\fill[red!18] (\ax,0) arc[start angle=20.49,end angle=-39.51,radius=1]
  arc[start angle=260.49,end angle=200.49,radius=1] -- cycle;
\draw[thick] (\ax,0) arc[start angle=20.49,end angle=80.49,radius=1]
  arc[start angle=140.49,end angle=260.49,radius=1]
  arc[start angle=-39.51,end angle=20.49,radius=1];
\draw[gray!70,dashed] (0,0) circle (1);
\draw[gray!45] (0.24,0) circle (1);
\begin{scope}
\clip (0,0) circle (1);
\fill[black,fill opacity=0.13] (1.4,0) circle (1);
\draw[gray!70,dashed] (1.4,0) circle (1);
\end{scope}
\draw (\ax,0) circle (1);
\draw[gray] ($(\ax,0)!-0.12!(-0.45,-0.35)$) -- ($(\ax,0)!1.12!(-0.45,-0.35)$);
\draw[->,>=stealth] (0,0) -- (1.4,0);
\foreach \p in {(-0.15,0.55),(0.05,-0.72),(-0.12,0.32),(0.22,0.5),(-0.3,0.05),(0.5,0.62)}
  \node[outu] at \p {};
\foreach \p in {(0.6,0.3),(0.7,-0.3),(0.85,0.1),(0.62,-0.58),(0.72,0.5)}
  \node[inu] at \p {};
\node[star,star points=5,fill=black,inner sep=1.2pt,label={[label distance=-2pt]left:$z$}] at (-0.45,-0.35) {};
\node[rectangle,draw,fill=white,inner sep=1.4pt,label={[label distance=-2pt]above:$c$}] at (0,0) {};
\node[dot,label={[label distance=-3pt]below right:$a_{\tau_z}$}] at (\ax,0) {};
\node[dot,label={[label distance=-1pt]below:$u$}] at (1.4,0) {};
\node[gray!50!black] at (-0.88,-0.92) {$D(c,1)$};
\node[right] at (1.17,0.78) {$D(a_{\tau_z},1)$};
\draw[gray!50!black,thin] (1.12,-0.98) -- (0.69,-0.62);
\node[gray!50!black,below right=-2pt] at (1.12,-0.98) {$D(u,1)$};
\node[below] at (0.4,-1.12) {(b)};
\end{scope}
\end{tikzpicture}
\caption{(a) A star ordering step at $c$.
Removed neighbors are crossed out, and those not adjacent to $q_i$ are hollow.
The set $S_i^\sigma$ lies in $D(c,\rho_i)\cap D(q_i,1)$, whose halves (blue and red) are cliques (circles and squares) by \cref{lem:geom}.
(b) The proof of \cref{lem:prefix}: as $a_t$ moves from $c$ to $u$, the points of $J\cap N[u]$ (filled) stay in $D(a_t,1)$, and $z$ is the first point of $J\setminus N[u]$ (hollow) to leave it.}
\label{fig:star}
\end{figure}
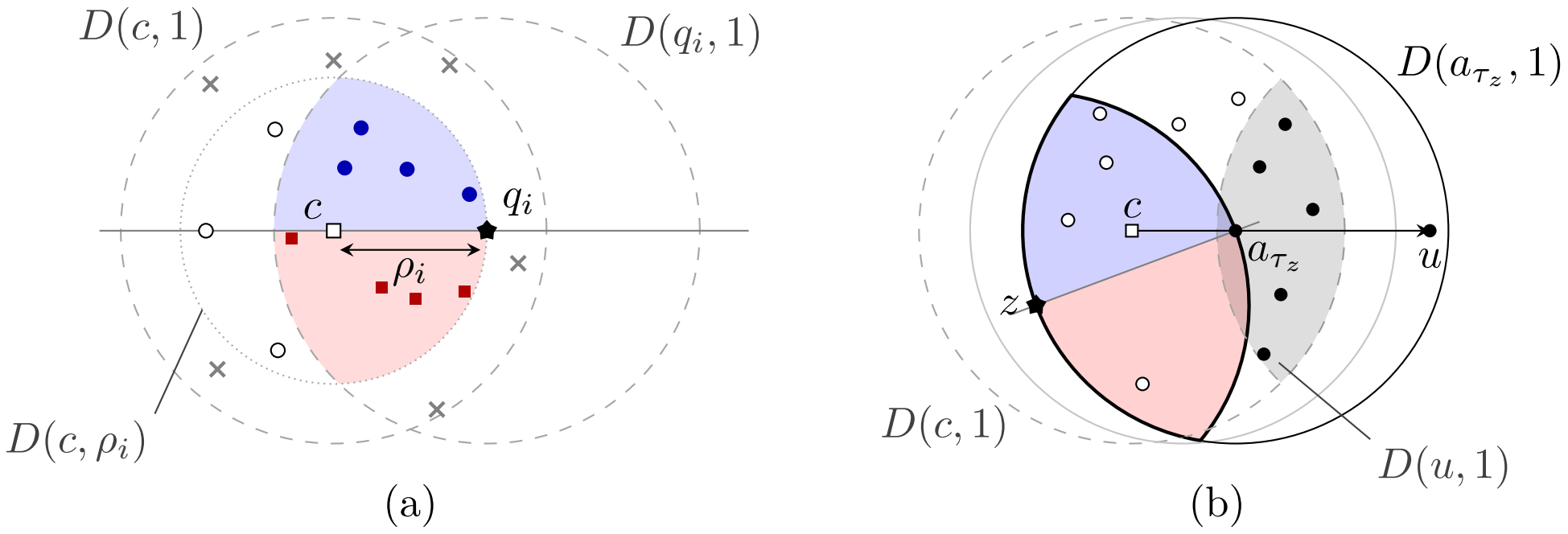

\begin{lemma}\label{lem:udg-cbso}
If $G$ is a UDG, then $G$ has a CBSO at every vertex~$c$.
\end{lemma}
\begin{proof}
Fix a model $p$ and order $N(c)$ by non-increasing distance from $p(c)$, breaking ties arbitrarily; see \cref{fig:star}(a).
Let $\rho_i=\|p(c)p(q_i)\|\le1$, and let $J_i=\{q_i,\dots,q_s\}$, so that $S_i^\sigma=N(q_i)\cap J_i$ and $p(J_i)\subseteq D(p(c),\rho_i)$.
If $\rho_i=0$, all of $J_i$ is mapped to $p(c)$ and is a clique.
Otherwise let $a=p(q_i)+(p(c)-p(q_i))/\rho_i$ be the point at distance~$1$ from $p(q_i)$ on the ray through $p(c)$; see \cref{fig:lens}(b).
Then $\|a\,p(c)\|=1-\rho_i$, so $p(J_i)\subseteq D(p(c),\rho_i)\subseteq D(a,1)$, as in~\cite[Section~3.2, Case~1]{EspenantKM26}, and $G[S_i^\sigma]$ is co-bipartite by \cref{lem:geom}.
\end{proof}

Fix a vertex $c$, which we call the \emph{anchor}.
For $J\subseteq N(c)$, call $q\in J$ \emph{eligible for $J$} if $G[N(q)\cap J]$ is co-bipartite.
For $Z\subseteq N(c)$, a \emph{peeling of $Z$ at $c$} starts with $J=N(c)$ and repeatedly removes from $J$ a vertex of $Z\cap J$ that is eligible for~$J$, until no vertex of $Z\cap J$ is eligible.
It is \emph{complete} if it removes all of~$Z$.
The next two lemmas show that, in a UDG, every peeling at $c$ is complete for $Z=N(c)$ and for $Z=N(c)\setminus N[u]$, where $u$ is any vertex.

\begin{lemma}\label{lem:mono-star}
If $q$ is eligible for $J$ and $q\in J'\subseteq J$, then $q$ is eligible for $J'$.
If $G$ has a CBSO at $c$, then every non-empty $J\subseteq N(c)$ contains a vertex eligible for~$J$.
Consequently, if $G$ is a UDG, every peeling of $N(c)$ at $c$ is complete, and its removal order is a CBSO.
\end{lemma}
\begin{proof}
The first claim follows from heredity.
For the second, we argue as in the proof that the greedy algorithm finds a CNEEO~\cite{RaghavanS03}: let $q_i$ be the first vertex of a CBSO $\sigma$ in $J$.
Then $J\subseteq\{q_i,\dots,q_s\}$, so $N(q_i)\cap J\subseteq S_i^\sigma$ induces a co-bipartite graph.
The last claim follows from the second and \cref{lem:udg-cbso}.
\end{proof}

The next lemma is the geometric core of our deterministic algorithm.

\begin{lemma}\label{lem:prefix}
Let $G$ be a UDG, let $c,u\in V$, and let $J\subseteq N(c)$ with $J\setminus N[u]\ne\emptyset$.
Then some $z\in J\setminus N[u]$ is eligible for~$J$.
Consequently, every peeling of $N(c)\setminus N[u]$ at $c$ is complete.
\end{lemma}
\begin{proof}
Fix a model $p$; see \cref{fig:star}(b).
For $t\in[0,1]$ let $a_t=p(c)+t\,(p(u)-p(c))$, and for $w\in J$ let $f_w(t)=\|a_t\,p(w)\|$, a convex function of $t$ with $f_w(0)\le1$.
If $w\in N[u]$, then also $f_w(1)\le1$, so $f_w(t)\le1$ for all $t\in[0,1]$ by convexity.
If $w\in J\setminus N[u]$, then $f_w(1)>1$, so by convexity and continuity $\{t\in[0,1]:f_w(t)\le1\}=[0,\tau_w]$ for some $\tau_w<1$ with $f_w(\tau_w)=1$.
Let $z\in J\setminus N[u]$ minimize $\tau_z$.
Then $p(J)\subseteq D(a_{\tau_z},1)$ and $\|a_{\tau_z}\,p(z)\|=1$, so $z$ is eligible for $J$ by \cref{lem:geom}.
The second claim follows, since $J\setminus N[u]=J\cap(N(c)\setminus N[u])$.
\end{proof}

In words: slide a unit disk from $p(c)$ to $p(u)$; the vertices of $J\cap N[u]$ never leave it, and the first to leave lies on the boundary of a unit disk containing~$J$.
If a peeling of $Z$ at $c$ stops at $J$ with $Z\cap J\ne\emptyset$, then $G$ is not a UDG by \cref{lem:mono-star,lem:prefix}, and $(c,J)$ certifies this if $Z=N(c)$, and $(c,u,J)$ if $Z=N(c)\setminus N[u]$.
The certificate is checked by verifying $J\subseteq N(c)$, $Z\cap J\ne\emptyset$, and that $\cG[N(q)\cap J]$ is not bipartite for each $q\in Z\cap J$.

\begin{lemma}\label{lem:star-clique}
Let $\sigma$ be any ordering of $N(c)$, and let $K$ be a clique containing $c$ with $|K|\ge2$.
If $q_i$ is the first vertex of $K\setminus\{c\}$ in $\sigma$, then $K\setminus\{c,q_i\}\subseteq S_i^\sigma$.
Conversely, $\{c,q_i\}$ together with a clique of $G[S_i^\sigma]$ is a clique.
\end{lemma}
\begin{proof}
Every $w\in K\setminus\{c,q_i\}$ is a neighbor of $c$ after $q_i$ in $\sigma$ and is adjacent to $q_i$.
The converse holds since $S_i^\sigma\subseteq N(c)\cap N(q_i)$.
\end{proof}

\begin{lemma}\label{lem:dominance}
Let $K$ be a maximal clique, $c\in K$, and $u\in N(c)\setminus K$.
Then $K$ meets $N(c)\setminus N[u]$.
\end{lemma}
\begin{proof}
Otherwise $K\subseteq N(u)$, as $c\in N(u)$, so $K\cup\{u\}$ is a larger clique.
\end{proof}

\section{Non-Adjacency Networks}\label{sec:network}

The peeling of \cref{sec:star} needs, for every neighbor of the anchor, a bipartiteness test on a shrinking subgraph of the complement and one maximum matching.
The complement of $G[N(c)]$ may have $\Theta(\deg(c)^2)$ edges, so we represent it implicitly, by a directed acyclic graph in which non-adjacent pairs are joined by paths, much like a biclique cover.
Both problems can be solved in time almost linear in the size of this graph.
With one arc per non-adjacent pair, this matches the $O(n^{4+o(1)})$ bound of the introduction; \cref{sec:det,sec:sample} build much smaller networks from segment trees.

In this section, fix $X\subseteq V$ with $|X|=s\ge1$; we will take $X=N(c)$.
A \emph{non-adjacency network}, or \emph{network}, of $X$ is a directed acyclic graph $\mathcal{D}$ with a source $x\lt$ and a sink $x\rt$ for each $x\in X$, and possibly other nodes, called \emph{internal}, such that for all $x,y\in X$ there is a path from $x\lt$ to $y\rt$ if and only if $x\ne y$ and $xy\notin E$.
Its \emph{size} $|\mathcal{D}|$ counts its nodes and arcs.
In circuit complexity, these are rectifier (or OR) circuits~\cite{JuknaS13,Lupanov56}.
For a node $w$, let $\Lft(w)$ be the set of $x\in X$ with $w$ reachable from $x\lt$, and $\Rgt(w)$ the set of $y\in X$ with $y\rt$ reachable from~$w$.
Every pair $(x,y)\in\Lft(w)\times\Rgt(w)$ is non-adjacent, and $\Lft(w)\cap\Rgt(w)=\emptyset$.

For an ordering $\pi$ of a set $Y\subseteq X$, a \emph{segment tree} over $\pi$ is a balanced binary tree whose leaves are the sinks $y\rt$, $y\in Y$, in the order~$\pi$, and whose arcs go from each node to its children.
The \emph{canonical nodes} of a run of a subset of $Y$ are the $O(\log s)$ maximal nodes of the tree whose leaves lie in the run, so the sinks reachable from them are those of the run.

For an explicit graph, fully dynamic bipartiteness takes polylogarithmic amortized time per update~\cite{HenzingerK99,HolmLT01}.
The next lemma does so for a complement given by a network.

\begin{lemma}[dynamic bipartiteness]\label{lem:cdynbip}
Let $\mathcal{D}$ be a network of $X$ and $U\subseteq X$.
There is a deterministic data structure that maintains a set $\mathcal{L}\subseteq U$, initially $\mathcal{L}=U$, under deletions, and reports, initially and after each deletion, whether $\cG[\mathcal{L}]$ is bipartite.
Its total running time over any sequence of deletions is $O(|\mathcal{D}|\log^2|\mathcal{D}|)$.
\end{lemma}
\begin{proof}
Let $H=\cG[\mathcal{L}]$, and let $H_2=H\times K_2$ be its bipartite double cover, with vertices $(x,0),(x,1)$ for $x\in\mathcal{L}$ and edges $(x,b)(y,1-b)$ for $xy\in E(H)$.
A component of $H$ lifts to two components of $H_2$ if it is bipartite, and to one otherwise, so $H$ is bipartite if and only if $H_2$ has twice as many components as $H$, a criterion used by Ahn, Guha, and McGregor~\cite{AhnGM12}.

Call a source $x\lt$ or a sink $x\rt$ \emph{active} if $x\in\mathcal{L}$, and an internal node $w$ active if $\Lft(w)\cap\mathcal{L}$ and $\Rgt(w)\cap\mathcal{L}$ are both non-empty.
We maintain a graph $\hat H_2$ with vertices $(x,b)$ for $x\in X$ and $w_b$ for each internal node $w$, $b\in\{0,1\}$.
For each arc between two active nodes and each $b$, $\hat H_2$ has one edge: an arc $x\lt w$ gives $(x,b)w_{1-b}$, an arc $ww'$ gives $w_bw'_b$, an arc $w\,y\rt$ gives $w_b(y,b)$, and an arc $x\lt y\rt$ gives $(x,b)(y,1-b)$.
Thus a path from $x\lt$ to $y\rt$ through active nodes yields a path from $(x,b)$ to $(y,1-b)$.

We claim that two vertices $(x,b),(y,b')$ with $x,y\in\mathcal{L}$ are connected in $\hat H_2$ if and only if they are connected in~$H_2$.
If $xy\in E(H)$, every node on a path from $x\lt$ to $y\rt$ is active, so $(x,b)$ and $(y,1-b)$ are connected in $\hat H_2$.
Conversely, for an active internal node $w$ and $x\in\Lft(w)\cap\mathcal{L}$, the vertex $(x,1-b)$ is adjacent in $H_2$ to all of $(\Rgt(w)\cap\mathcal{L})\times\{b\}$.
Hence this set lies in one component $\kappa_{w,b}$ of~$H_2$, which also contains $(\Lft(w)\cap\mathcal{L})\times\{1-b\}$.
Map each $(x,b)$ with $x\in\mathcal{L}$ to its component in $H_2$, and each $w_b$ with $w$ active to~$\kappa_{w,b}$.
Every edge of $\hat H_2$ joins two vertices with the same image: for an arc $ww'$ this holds because $\Rgt(w')\subseteq\Rgt(w)$, and for the other arcs by the definition of $\kappa_{w,b}$.
This proves the claim.
Moreover, each $w_b$ with $w$ active is connected to some $(y,b)$ with $y\in\Rgt(w)\cap\mathcal{L}$, and all other vertices of $\hat H_2$ are isolated.
Hence the number of components of $H_2$ is that of $\hat H_2$ minus $2|X\setminus\mathcal{L}|$ minus twice the number of inactive internal nodes.
By the same argument, the components of $H$ are obtained in the same way from the graph $\hat H$ built with one copy of each node and vertex, in which every arc between active nodes gives one edge.

We store $\hat H$ and $\hat H_2$, keeping edge multiplicities, in the deterministic fully dynamic connectivity structure of~\cite{HolmLT01}, which takes $O(\log^2|\mathcal{D}|)$ amortized time per update and reports whether it joins or splits components.
Each node keeps two flags, whether $\Lft(w)\cap\mathcal{L}\ne\emptyset$ and whether $\Rgt(w)\cap\mathcal{L}\ne\emptyset$, together with the number of in-neighbors with the first flag set and of out-neighbors with the second flag set.
Initially all of this is computed by a forward and a backward search in $O(|\mathcal{D}|)$ time, after deleting the elements of $X\setminus U$.
When $x$ is deleted from $\mathcal{L}$, the flags of $x\lt$ and $x\rt$ are cleared, the counters of their neighbors are decremented, and a node whose counter drops to zero clears its flag recursively.
The total time to clear each flag at most once is $O(|\mathcal{D}|)$.
When a node becomes inactive, the edges of $\hat H$ and $\hat H_2$ at it are deleted.
No edge is inserted later, so there are $O(|\mathcal{D}|)$ updates.
\end{proof}

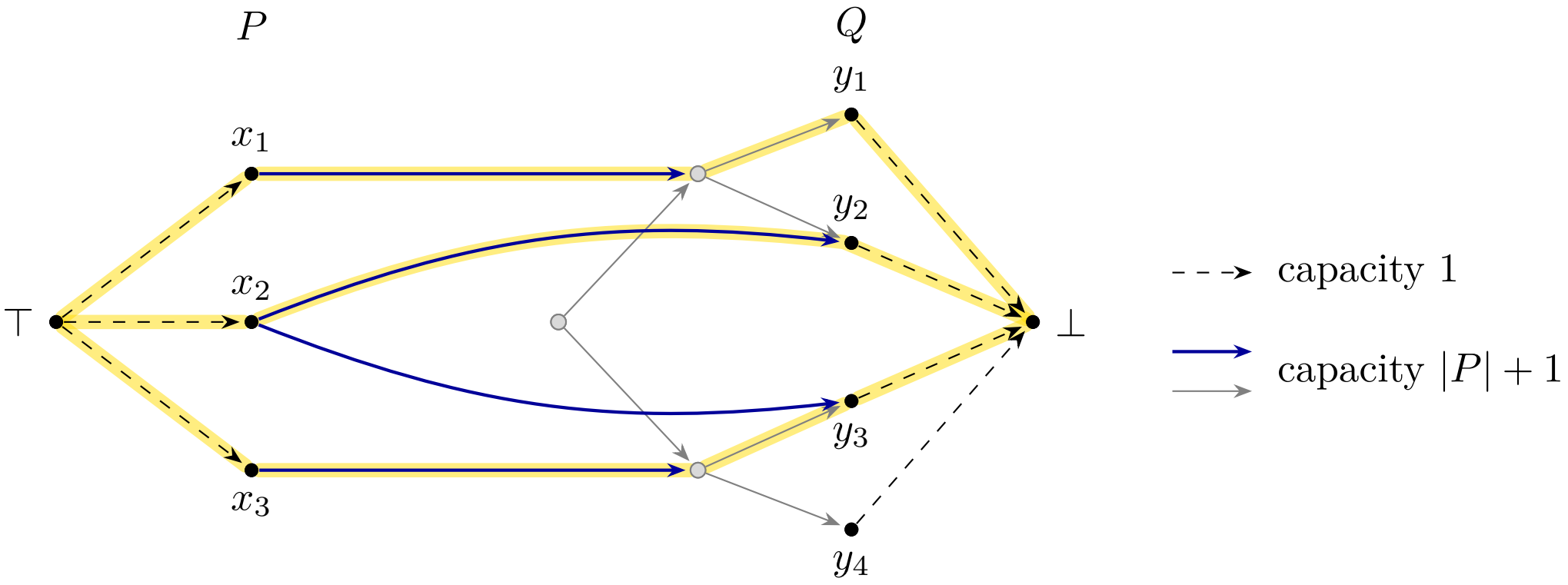
\begin{figure}[t]
\centering
\begin{tikzpicture}[x=1.2cm,y=0.85cm,
  v/.style={circle,fill,inner sep=1.2pt},
  tnode/.style={circle,draw=gray,fill=gray!30,inner sep=1.3pt},
  arc/.style={-{Stealth[length=4.5pt]},shorten >=1pt},
  big/.style={arc,blue!60!black,thick},
  flow/.style={line width=3.5pt,yellow!80!orange,opacity=0.5,line cap=round,line join=round}]
\node[v,label=left:$\top$] (s) at (0,0) {};
\node[v,label=right:$\bot$] (t) at (7,0) {};
\node[v,label=above:$x_1$] (x1) at (1.4,1.5) {};
\node[v,label=above:$x_2$] (x2) at (1.4,0) {};
\node[v,label=below:$x_3$] (x3) at (1.4,-1.5) {};
\node[tnode] (r) at (3.6,0) {};
\node[tnode] (v12) at (4.6,1.5) {};
\node[tnode] (v34) at (4.6,-1.5) {};
\node[v,label=above:$y_1$] (y1) at (5.7,2.1) {};
\node[v,label=above:$y_2$] (y2) at (5.7,0.8) {};
\node[v,label=below:$y_3$] (y3) at (5.7,-0.8) {};
\node[v,label=below:$y_4$] (y4) at (5.7,-2.1) {};
\draw[flow] (s) -- (x1) -- (v12) -- (y1) -- (t);
\draw[flow] (s) -- (x2) to[bend left=14] (y2) -- (t);
\draw[flow] (s) -- (x3) -- (v34) -- (y3) -- (t);
\foreach \x in {x1,x2,x3} \draw[arc,dashed] (s) -- (\x);
\foreach \y in {y1,y2,y3,y4} \draw[arc,dashed] (\y) -- (t);
\foreach \a/\b in {r/v12,r/v34,v12/y1,v12/y2,v34/y3,v34/y4} \draw[arc,gray] (\a) -- (\b);
\draw[big] (x1) -- (v12);
\draw[big] (x2) to[bend left=14] (y2);
\draw[big] (x2) to[bend right=14] (y3);
\draw[big] (x3) -- (v34);
\foreach \n in {s,t,x1,x2,x3,y1,y2,y3,y4} \node[v] at (\n) {};
\foreach \n in {r,v12,v34} \node[tnode] at (\n) {};
\node at (1.4,3.0) {$P$};
\node at (5.7,3.0) {$Q$};
\begin{scope}[shift={(8,0.5)}]
\draw[arc,dashed] (0,0) -- (0.6,0);
\node[right] at (0.65,0) {capacity $1$};
\draw[big] (0,-0.8) -- (0.6,-0.8);
\draw[arc,gray] (0,-1.2) -- (0.6,-1.2);
\node[right] at (0.65,-1) {capacity $|P|+1$};
\end{scope}
\end{tikzpicture}
\caption{The flow network of \cref{lem:cflow} for a network built from a segment tree (gray), with $P=\{x_1,x_2,x_3\}$ and $Q=(y_1,\dots,y_4)$, where $Q\setminus N(x_1)=\{y_1,y_2\}$, $Q\setminus N(x_2)=\{y_2,y_3\}$, and $Q\setminus N(x_3)=\{y_3,y_4\}$.
A maximum flow is highlighted.}
\label{fig:flow}
\end{figure}

Bipartite maximum matchings can be found by a flow network on a compressed graph, with a node for each biclique of an edge partition or, more generally, any graph whose reachability gives the adjacencies~\cite{FederM95}.
The next lemma uses this flow network, with almost-linear maximum flow and large internal capacities, to find a maximum independent set.

\begin{lemma}[co-bipartite clique]\label{lem:cflow}
Let $\mathcal{D}$ be a network of $X$ and $S\subseteq X$ with $G[S]$ co-bipartite.
Given $\mathcal{D}$ and $S$, a maximum clique of $G[S]$ can be found deterministically in $|\mathcal{D}|^{1+o(1)}$ time.
\end{lemma}
\begin{proof}
Let $H=\cG[S]$, which is bipartite.
Build the graphs $\hat H$ and $\hat H_2$ of \cref{lem:cdynbip} for $\mathcal{L}=S$ in $O(|\mathcal{D}|)$ time and compute their components by breadth-first search.
In each component of $H$ fix a vertex $x_0$, and put $x$ into $P$ if $(x,0)$ and $(x_0,0)$ are connected in $\hat H_2$, and into $Q$ otherwise.
This $2$-colors $H$, so $P$ and $Q$ are cliques of~$G$.
Build a flow network with a source $\top$, a sink $\bot$, arcs $\top x\lt$ of capacity~$1$ for $x\in P$, arcs $y\rt\bot$ of capacity~$1$ for $y\in Q$, and the arcs of $\mathcal{D}$ between active nodes with capacity $|P|+1$; see \cref{fig:flow}.
Every $\top$--$\bot$ path has the form $\top\,x\lt\cdots y\rt\,\bot$ with $x\in P$, $y\in Q$, and $xy\in E(H)$, and every edge of $H$ lies on such a path.
The cut of all arcs $\top x\lt$ has capacity $|P|$, so a minimum cut consists of arcs $\top x\lt$ and $y\rt\bot$ only, and the corresponding vertices form a minimum vertex cover of~$H$.
The remaining vertices form a maximum independent set of $H$, that is, a maximum clique of $G[S]$.
A maximum flow, and hence a minimum cut, takes almost-linear time~\cite{ChenKLPGS25,vdBrandCKLPGSS23}.
\end{proof}

\begin{lemma}\label{lem:anchor}
Let $c\in V$ with $s=\deg(c)\ge1$, let $Z\ne\emptyset$ be $N(c)$ or $N(c)\setminus N[u]$ for a vertex~$u$, and let $\mathcal{D}$ be a network of $N(c)$ with $|\mathcal{D}|\le n^{O(1)}$.
Given an adjacency matrix of $G$ and $\mathcal{D}$, one can compute deterministically in $O(|Z|\,|\mathcal{D}|\cdot n^{o(1)})$ time either a certificate that $G$ is not a UDG, or a clique $K_Z\ni c$ such that $|K_Z|\ge|K|$ for every clique $K\ni c$ that meets~$Z$.
\end{lemma}
\begin{proof}
Let $J=N(c)$, and for $z\in Z$ let $S_z=N(z)\cap J$, which shrinks as $J$ does.
For each $z\in Z$, create the structure of \cref{lem:cdynbip} with $U=N(z)\cap N(c)$, computed in $O(s)$ time; its live set is always $S_z$.
Enqueue every $z$ whose structure reports bipartiteness.
While the queue is non-empty, remove $z$ from it, compute a maximum clique of $G[S_z]$ by \cref{lem:cflow}, and record it together with $c$ and $z$.
Then remove $z$ from $J$, delete $z$ from the structures of the $z'\in Z\cap J\cap N(z)$, and enqueue those that became bipartite.
Since the sets $S_z$ only shrink, every vertex is enqueued at most once, and the removals form a peeling of $Z$ at~$c$.

If the queue empties with $Z\cap J\ne\emptyset$, return the certificate $(c,J)$ or $(c,u,J)$ discussed after \cref{lem:prefix}.
Otherwise the peeling is complete; let $z_1,\dots,z_k$ be the removal order, extended by the rest of $N(c)$ to an ordering $\sigma$ of $N(c)$, so $S_i^\sigma$ is the set $S_{z_i}$ at the removal of~$z_i$.
If $K\ni c$ is a clique that meets $Z$, the first vertex of $K\setminus\{c\}$ in $\sigma$ is some $z_i$, so by \cref{lem:star-clique} the clique recorded at $z_i$ has at least $|K|$ vertices.
Return the largest recorded clique as~$K_Z$.

By \cref{lem:cdynbip,lem:cflow}, each $z\in Z$ costs $O(|\mathcal{D}|\log^2|\mathcal{D}|)+|\mathcal{D}|^{1+o(1)}=|\mathcal{D}|\cdot n^{o(1)}$, plus $O(s)$ to compute $U$ and $O(|Z|)$ to find the structures to update when $z$ is removed.
\end{proof}

\section{Deterministic Algorithm}\label{sec:det}

By \cref{lem:anchor}, an anchor costs $|Z|$ times the size of its network, and one ordering of $V$ keeps both factors small.
If each anchor $c$ is visited after a neighbor $u$ with a similar neighborhood, a maximum clique whose first vertex is $c$ avoids $u$, so it suffices to take $Z=N(c)\setminus N[u]$, which is small.
In such an order, the neighborhoods within $N(c)$ change little from one vertex to the next, so they form few intervals.
A depth-first order of a minimum spanning forest of $G$, where an edge $uv$ weighs $|N[u]\symdiff N[v]|$, is such an order: by the packing lemma for set systems of bounded VC-dimension, the forest weighs $O(n\sqrt\omega)$ on UDGs, so the neighborhoods within each $N(c)$ form $O(\omega^{1.5})$ intervals in total.
Note that the underlying UDG geometry manifests itself in the similarity of neighborhoods, which is exploited by a single minimum spanning forest shared by all anchors.
It thus shapes the design and analysis of the algorithm but plays no role in its execution.

\begin{figure}[t]
\centering
\input{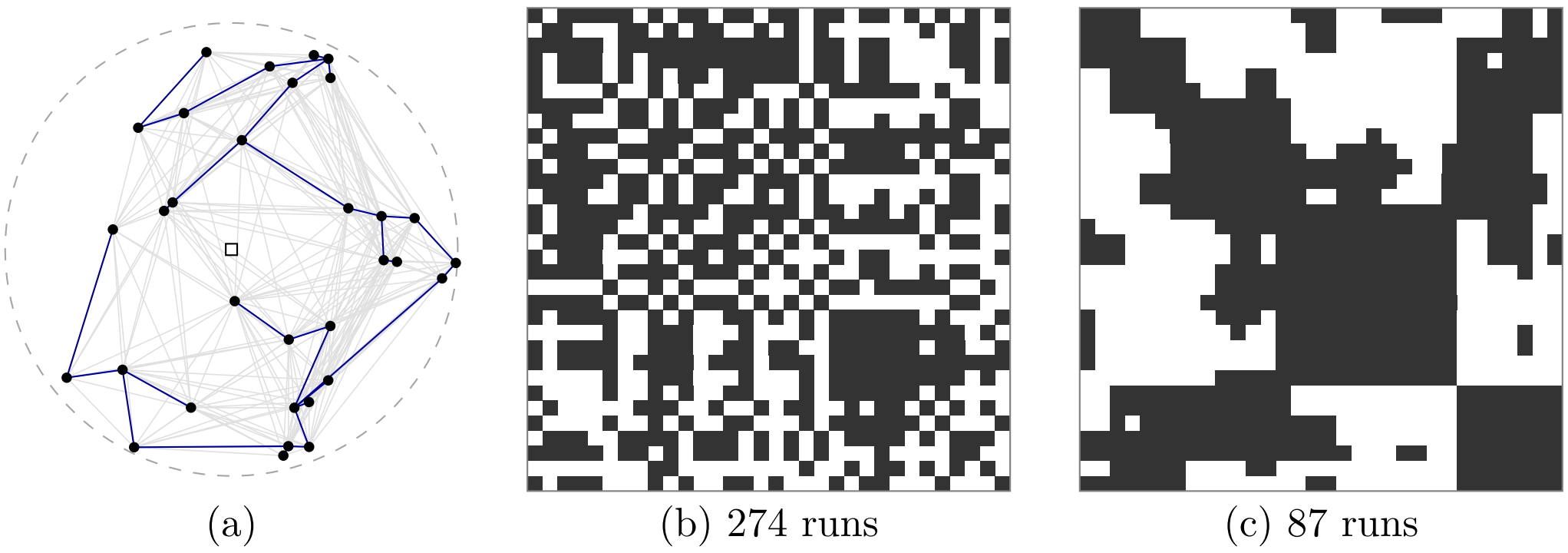}
\caption{(a) $s=32$ random points $X$ in $D(c,1)$ (the square is~$c$) and a minimum spanning tree in the Hamming metric $|(N[u]\symdiff N[v])\cap X|$, drawn with straight segments.
(b) Row $x$ of the matrix shows the set $N[x]\cap X$, with rows and columns in a random order; every black bar is one run.
(c) The same sets in a depth-first preorder of the tree.}
\label{fig:runs}
\end{figure}

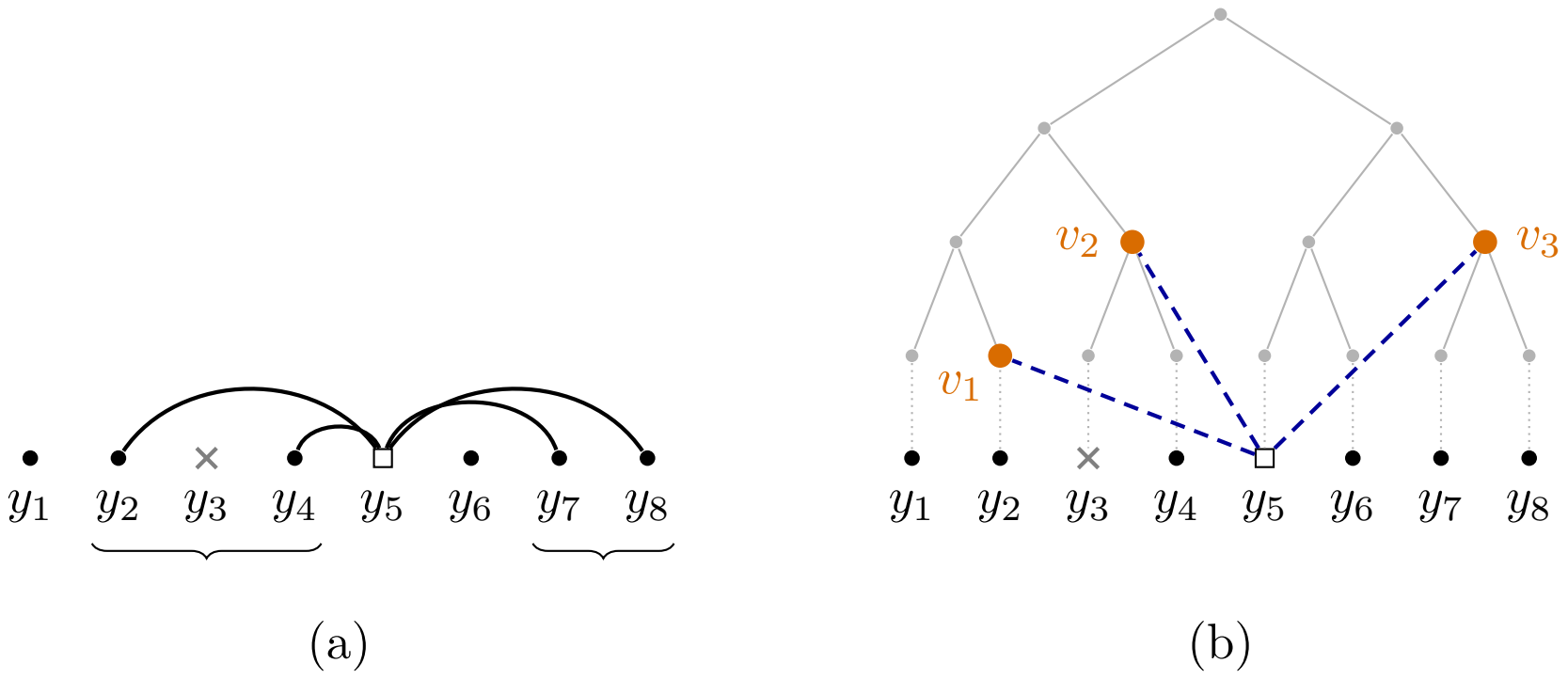
\begin{figure}[t]
\centering
\begin{tikzpicture}[x=0.62cm,y=0.8cm,
  elt/.style={circle,fill,inner sep=1.1pt},
  gone/.style={cross out,draw=gray,thick,inner sep=1.6pt},
  xnode/.style={rectangle,draw,fill=white,inner sep=1.8pt},
  tnode/.style={circle,fill=gray!60,inner sep=0.9pt},
  hub/.style={circle,fill=orange!85!black,inner sep=1.7pt},
  hubedge/.style={blue!60!black,densely dashed,thick}]
\begin{scope}[yshift=-0.9*0.8cm]
\foreach \i in {1,2,4,6,7,8} \node[elt] (a\i) at (\i,0) {};
\node[gone] (a3) at (3,0) {};
\node[xnode] (a5) at (5,0) {};
\foreach \i in {1,...,8} \node[below=3pt] at (\i,0) {$y_{\i}$};
\foreach \i/\b in {2/55,4/70,7/-70,8/-55} \draw[thick] (a5) to[bend right=\b] (a\i);
\draw[decorate,decoration={brace,mirror,amplitude=3pt}] (1.7,-0.75) -- (4.3,-0.75);
\draw[decorate,decoration={brace,mirror,amplitude=3pt}] (6.7,-0.75) -- (8.3,-0.75);
\node at (4.5,-1.65) {(a)};
\end{scope}
\begin{scope}[shift={(10,0)}]
\node[tnode] (r) at (4.5,3) {};
\node[tnode] (l) at (2.5,2) {};
\node[tnode] (rr) at (6.5,2) {};
\foreach \i/\j in {1/2,3/4,5/6,7/8} \node[tnode] (p\i) at (\i+0.5,1) {};
\foreach \i in {1,...,8} \node[tnode] (t\i) at (\i,0) {};
\draw[gray!60] (r) -- (l) (r) -- (rr) (l) -- (p1) (l) -- (p3) (rr) -- (p5) (rr) -- (p7);
\foreach \i/\j in {1/1,1/2,3/3,3/4,5/5,5/6,7/7,7/8} \draw[gray!60] (p\i) -- (t\j);
\foreach \i in {1,2,4,6,7,8} \node[elt] (b\i) at (\i,-0.9) {};
\node[gone] (b3) at (3,-0.9) {};
\node[xnode] (b5) at (5,-0.9) {};
\foreach \i in {1,...,8} {
  \draw[gray!60,densely dotted] (t\i) -- (b\i);
  \node[below=3pt] at (\i,-0.9) {$y_{\i}$};
}
\node[hub,label={[orange!85!black,label distance=-3pt]below left:$v_1$}] (h1) at (2,0) {};
\node[hub,label={[orange!85!black]left:$v_2$}] (h2) at (3.5,1) {};
\node[hub,label={[orange!85!black]right:$v_3$}] (h3) at (7.5,1) {};
\foreach \h in {h1,h2,h3} \draw[hubedge] (b5) -- (\h);
\node at (4.5,-0.9-1.65) {(b)};
\end{scope}
\end{tikzpicture}
\caption{(a) The edges at $x=y_5$ (square) in $\cG[\mathcal{L}]$ after deleting $y_3$; the braces mark the two runs of $N(c)\setminus N[x]$.
(b) In the interval network, $x\lt$ has arcs (dashed) to the canonical nodes $v_1,v_2,v_3$ of these runs, below which the segment tree reaches the sinks of $N(c)\setminus N[x]$.}
\label{fig:hubs}
\end{figure}

We choose one ordering of $V$ whose restriction to every neighborhood is short; see \cref{fig:runs}.
Let the weight of an edge $uv$ of $G$ be $d(u,v)=|N[u]\symdiff N[v]|$, let $T$ be a minimum spanning forest of $G$ with these weights, and let $\pi$ be a depth-first preorder of $T$, with the trees in any order.
For $c\in V$, let $\pi_c$ be $\pi$ restricted to $N(c)$, and $L_c$ its length for the sets $N[x]\cap N(c)$, $x\in N(c)$.
The \emph{interval network} $\mathcal{D}_{\pi_c}$ consists of a segment tree over $\pi_c$, the sources, and arcs from each $x\lt$ to the canonical nodes of the runs of $N(c)\setminus N[x]$ in~$\pi_c$.
It is a network of $N(c)$, since the sinks reachable from $x\lt$ are those of $N(c)\setminus N[x]$ (\cref{fig:hubs}).
Since $\runs_{\pi_c}(N(c)\setminus N[x])\le\runs_{\pi_c}(N[x]\cap N(c))+1$, \cref{lem:runs} with $B=Y=N(c)$ and $F_x=F^*_x=N[x]\cap N(c)$ shows that $|\mathcal{D}_{\pi_c}|=O((\deg(c)+L_c)\log n)$.

\begin{lemma}\label{lem:light}
If $G$ is a UDG, then $w(T)=O(n\sqrt\omega)$, and $L_c=O(\omega^{1.5})$ for every $c\in V$.
\end{lemma}
\begin{proof}
Fix a model and partition the plane into half-open square cells of side $1/\sqrt2$.
Let $V_C$ be the set of vertices mapped to a cell $C$; it is a clique, so $|V_C|\le\omega$.
Let $P_C$ be the set of vertices mapped within distance $1$ of $C$; it meets $O(1)$ cells, so $|P_C|=O(\omega)$, and each vertex lies in $P_C$ for $O(1)$ cells.
Call two cells \emph{close} if their distance is at most $1$; every edge of $G$ joins vertices of close cells.
For close cells $C,C'$, the sets $N[u]$ with $u\in V_C\cup V_{C'}$ are subsets of $P_C\cup P_{C'}$ with primal shatter function $O(j^2)$, and $V_C\cup V_{C'}$ is the union of two cliques of~$G$.
By \cref{lem:packing} with $|V_C\cup V_{C'}|\le\min(2\omega,|P_C\cup P_{C'}|)$, the edges of $T$ with both endpoints in $V_C\cup V_{C'}$ have total weight $O((|P_C|+|P_{C'}|)\sqrt\omega)$.
Summing over the $O(1)$ cells close to each cell gives $w(T)=O(\sqrt\omega\sum_C|P_C|)=O(n\sqrt\omega)$.

Now fix $c$.
The vertices of $\pi_c$ are in one component of $G$, hence in one tree of $T$, so $L_c\le2\sum_{uv\in T}|(N[u]\symdiff N[v])\cap N(c)|$ by \cref{lem:preorder}.
A term is non-zero only if $N[u]$ or $N[v]$ meets $N(c)$, so $u$ or $v$ is mapped within distance $2$ of~$p(c)$.
Such edges lie in $O(1)$ pairs of close cells near $p(c)$, each with $|P_C|=O(\omega)$, so $L_c=O(\omega^{1.5})$ by the bound above.
\end{proof}

\begin{theorem}\label{thm:det}
There is a deterministic algorithm that, given a graph $G$, either computes a maximum clique of $G$ or correctly reports that $G$ is not a UDG, in $O((m+n\omega^2)\cdot n^{o(1)})=O(n^{3+o(1)})$ time.
On UDGs this is $O(n\omega^2\cdot n^{o(1)})$.
\end{theorem}
\begin{proof}
Apply \cref{thm:approx}, and stop if it reports that $G$ is not a UDG; otherwise $\Delta+1\le25\omega$.
For every edge $uv$, compute $|N[u]\cap N[v]|$ by scanning the shorter adjacency list and querying the adjacency matrix, and set $d(u,v)=|N[u]|+|N[v]|-2|N[u]\cap N[v]|$.
Compute $T$, root each tree, and compute $\pi$.
Visit the vertices $c$ in the order $\pi$ and record $\{c\}$.
Let $Z=Z_c$, where $Z_c=N(c)$ if $c$ is a root, and $Z_c=N(c)\setminus N[u]$ if $c$ has parent~$u$.
If $Z\ne\emptyset$, sort $N(c)$ by $\pi$ to get $\pi_c$, compute the runs of $N(c)\setminus N[x]$ in $\pi_c$ for every $x\in N(c)$ with the adjacency matrix, build the interval network $\mathcal{D}_{\pi_c}$, and apply \cref{lem:anchor}.
If it returns a certificate, report that $G$ is not a UDG; otherwise record $K_Z$.
Finally return the largest recorded clique.

Let $K^*$ be a maximum clique with $|K^*|\ge2$, and let $c$ be its first vertex in~$\pi$.
If $c$ is a root, $K^*$ meets $Z=N(c)$.
Otherwise the parent $u$ of $c$ precedes $c$ in $\pi$ and is adjacent to $c$, so $u\notin K^*$, and $K^*$ meets $Z$ by \cref{lem:dominance}.
In both cases $|K_Z|\ge|K^*|$ by \cref{lem:anchor}.

Now let $G$ be a UDG, so $\Delta<6\omega$ (\cref{sec:prelim}).
The weights take $O(m\Delta)=O(n\omega^2)$ time, $T$ and $\pi$ take $O(m\log n)$, and the runs and networks take $O(\deg(c)^2\log n)$ per vertex~$c$.
By \cref{lem:light}, $|\mathcal{D}_{\pi_c}|=O((\deg(c)+L_c)\log n)=O(\omega^{1.5}\log n)$, so \cref{lem:anchor} takes $O(|Z_c|\,\omega^{1.5}\cdot n^{o(1)})$ time.
If $c$ has parent $u$, then $|Z_c|\le d(c,u)$, so these vertices contribute $\sum_c|Z_c|\le w(T)=O(n\sqrt\omega)$.
A root $c$ has $|Z_c|=\deg(c)$, and its tree has more than $\deg(c)$ vertices, so the roots contribute at most $n$.
The total is $O(n\omega^2\cdot n^{o(1)})=O(n(\Delta+1)^2\cdot n^{o(1)})$.
On any input, the steps other than the calls to \cref{lem:anchor} take $O(n(\Delta+1)^2\log n)$ time, and we report that $G$ is not a UDG before a call that would bring $\sum_c|Z_c|\,|\mathcal{D}_{\pi_c}|$ above $\beta n(\Delta+1)^2\log n$, which bounds this sum on UDGs for a constant~$\beta$.
Adding the $O(n+m)$ time of \cref{thm:approx} and using $\Delta+1\le25\omega$ gives the bounds, since $m=O(n\omega)$ on UDGs.
\end{proof}

The term $m$ in \cref{thm:det} matters only if the algorithm of \cref{thm:approx} reports that $G$ is not a UDG, since otherwise $\Delta+1\le25\omega$ and hence $m=O(n\omega)$; for instance, for large $n$, it does so for $K_{n/2,n/2}$, which has $\omega=2$ and $\Theta(n^2)$ edges.

\section{Monte Carlo Algorithm}\label{sec:sample}

Randomness helps twice.
A random vertex lies in a fixed maximum clique with probability $\omega/n$, so $O((n/\omega)\log n)$ random anchors suffice instead of~$n$, and this alone easily matches the deterministic $O(n^{3+o(1)})$ bound.
At an anchor $c$ of degree $s$, the adjacencies to $s^{1/3}$ random neighbors of $c$ sort the other neighbors into classes of vertices whose neighborhoods within $N(c)$ differ in only $\tilde O(s^{2/3})$ vertices.
The vertices of a class share most of their non-neighbors, which are then represented once for the whole class, and only the few vertices that distinguish members of the class need a separate structure.
Matou\v{s}ek's shallow partition theorem~\cite{Matousek92} bounds the expected size of this network by $\tilde O(s^{4/3})$.
Chan's algorithm uses geometric biclique covers of size $\tilde O(n^{4/3})$~\cite{GaoGGMSSZ25,KeilM25}; our networks are built from the graph, and the geometry enters only in their analysis, through the lifting of unit disks to halfspaces in~$\R^3$.

\subsection{Sampled Networks}

\begin{figure}[t]
\centering
\input{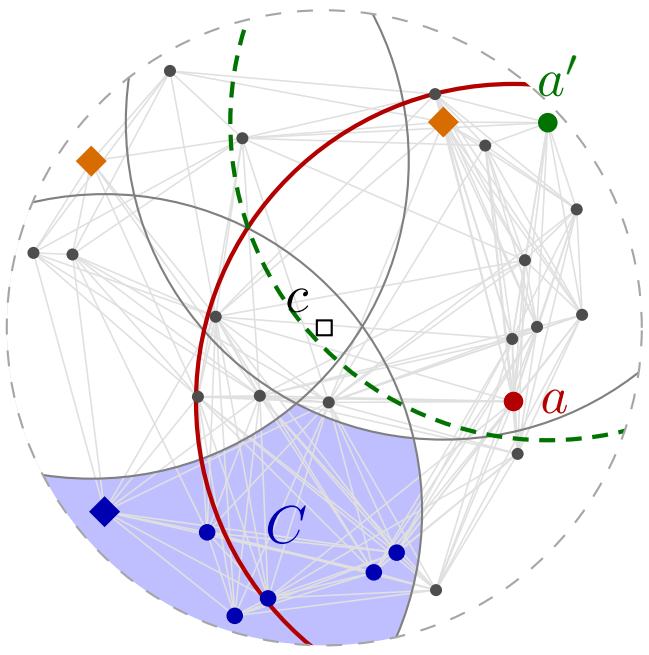}
\caption{Classes for $s=27$ points $X$ in $D(c,1)$ (the square is~$c$) and a sample $A$ of $r=3$ points (diamonds): two vertices are in the same class if they lie in the same unit disks centered at $A$ (gray).
The disk of $a\in\Conf(C)$ (red) splits the class $C$ (blue); that of $a'\in\Out(C)$ (green) misses~it.}
\label{fig:classes}
\end{figure}

Throughout this subsection, fix $c\in V$, let $X=N(c)$ with $s=|X|\ge2$, and let $R_u=N[u]\cap X$ for $u\in X$.
Let $r=\lceil s^{1/3}\rceil$, and let $A$ be a uniformly random subset of $X$ of size~$r$.
Partition $X$ into \emph{classes}, two vertices $y,y'$ being in the same class if $R_y\cap A=R_{y'}\cap A$, and let $t$ be the number of classes.
For a class $C$ let
\[
\Out(C)=\{a\in X:N[a]\cap C=\emptyset\},\qquad
\Conf(C)=\{a\in X:\emptyset\ne N[a]\cap C\ne C\},
\]
and $m_C=|\Conf(C)|$; see \cref{fig:classes}.
For $y\in C$, the set $X\setminus N[y]$ is the disjoint union of $\Out(C)$ and $\Conf(C)\setminus N[y]$.
Let $Y_0$ contain one representative $y_C$ of each class~$C$.

The \emph{sampled network} $\mathcal{D}_A$ consists of the sources, the sinks, and the following parts.
\begin{itemize}
\item A segment tree over an ordering $\pi'$ of $X$ and, for each class $C$, a node with arcs from $y\lt$ for $y\in C$ and arcs to the canonical nodes of the runs of $\Out(C)$ in~$\pi'$.
\item For each class $C$, a segment tree over an ordering $\pi'_C$ of $\Conf(C)$ and arcs from $y\lt$, for $y\in C$, to the canonical nodes of the runs of $\Conf(C)\setminus N[y]$ in~$\pi'_C$.
\end{itemize}
The sinks reachable from $y\lt$ are those of $\Out(C)\cup(\Conf(C)\setminus N[y])=X\setminus N[y]$, so $\mathcal{D}_A$ is a network of $X$ for every graph, every sample $A$, and every choice of orderings.
For $\pi'$ we take a depth-first preorder of an approximate minimum spanning tree of $X$ under the distance $|(R_u\symdiff R_v)\cap Y_0|$, and for $\pi'_C$ one of $\Conf(C)$ under $|(N[a]\symdiff N[b])\cap C|$.
These trees are computed by the randomized algorithm of Har-Peled, Indyk, and Motwani~\cite[Theorem~4.2]{HarPeledIM12}, which, with their parameters set to $3$ and $1/2$, finds a $6$-approximate minimum spanning tree of $M$ points in $\ell_1^d$ in $O(dM^{4/3}\log^3M)$ time.
It fails only if one of its $O(\log M)$ near-neighbor structures fails~\cite[Corollary~3.14]{HarPeledIM12}, which has probability $O(\log M/M)$.
If its output is not a spanning tree, which we check in linear time, we use an arbitrary ordering instead.

\begin{lemma}\label{lem:close}
Let $k=\lceil3s\ln s/r\rceil$.
With probability at least $1-1/(2s)$, every two vertices $y,y'$ in the same class satisfy $|R_y\symdiff R_{y'}|<k$.
\end{lemma}
\begin{proof}
This is a standard hitting-set argument; see~\cite{ChanCGKLZ25}.
Vertices $y,y'$ share a class exactly when $A$ misses $R_y\symdiff R_{y'}$.
If $|R_y\symdiff R_{y'}|\ge k$, this has probability at most $(1-k/s)^r\le e^{-kr/s}\le s^{-3}$, and there are fewer than $s^2/2$ pairs.
\end{proof}

\begin{lemma}\label{lem:shallow}
Let $G$ be a UDG with model $p$, let $B\subseteq V$ with $|B|=q$, and let $S_1,\dots,S_\ell\subseteq B$, each of the form $\{b\in B:\|p(b)z\|\le1\}$ or $\{b\in B:\|p(b)z\|>1\}$ for a point $z\in\R^2$, with $|S_i|\le k$, where $k\ge1$.
Then there is an ordering of $B$ in which $\sum_i\runs(S_i)=O(q+\ell\sqrt k\log(q/k+2))$.
\end{lemma}
\begin{proof}
For $b\in B$, let $S^*_b=\{i:b\in S_i\}$.
An index $i$ is in $S^*_b$ if and only if $\|p(b)z_i\|\le1$ (first form) or $\|p(b)z_i\|>1$ (second form), so, as in \cref{sec:prelim}, the family $\{S^*_b\}$ has primal shatter function $O(j^2)$, and \cref{lem:packing} applies with ground set $\{1,\dots,\ell\}$.

\emph{Small sets.}
For any $B$, let $T_B$ be a minimum spanning tree of the complete graph on $B$ with weights $|S^*_b\symdiff S^*_{b'}|$.
By \cref{lem:packing} with $\Gamma$ the complete graph on $B$ and $A=B$ a single clique, $w(T_B)=O(q+\ell\sqrt q)$, so by \cref{lem:preorder} a depth-first preorder of $T_B$ has length $O(q+\ell\sqrt q)$, and by \cref{lem:runs} the sets $S_i$ have $O(q+\ell\sqrt q)$ runs in total.
This proves the lemma for $q\le2k$.

\emph{Large sets.}
Let $q>2k$.
Lift $b\in B$ to $b^*=(p(b),\|p(b)\|^2)\in\R^3$.
Since $\|p(b)z\|\le1$ if and only if $\|p(b)\|^2-2\langle p(b),z\rangle+\|z\|^2-1\le0$, each $S_i$ is the set of lifted points in a closed or open halfspace.
As $B$ is finite, we can translate the bounding plane slightly so that it contains no lifted point and $S_i$ becomes the set of lifted points in an open halfspace bounded by a plane~$h_i$.
Then we perturb coincident lifted points so that they become distinct, without moving any of them across a plane~$h_i$.
Each $h_i$ is $(k+1)$-shallow in the sense of Matou\v{s}ek, since one of its open halfspaces contains at most $k$ points.
Let $\rho=q/(k+1)$, so that $1<\rho<q$.
By the partition theorem for shallow hyperplanes~\cite[Theorem~3.1]{Matousek92} in $\R^3$, there are pairwise disjoint classes $P_1,\dots,P_g$ partitioning $B$, with $k+1\le|P_j|<2(k+1)$ and $g\le\rho$, and relatively open simplices $\Pi_j\supseteq P_j^*$, such that each $h_i$ crosses $O(\log\rho)$ of the simplices, where a plane crosses a simplex if it meets the simplex but does not contain it.
If $h_i$ does not cross $\Pi_j$, then $\Pi_j$ lies in one open side of $h_i$, since $h_i$ contains no point of $P_j^*$; as $|P_j|>k\ge|S_i|$, the class $P_j$ is disjoint from~$S_i$.
Order each $P_j$ as in the small case, using only the sets $S_i$ whose plane crosses $\Pi_j$, and concatenate.
If $\ell_j$ such sets cross $\Pi_j$, they have $O(|P_j|+\ell_j\sqrt k)$ runs within $P_j$ in total, and $\sum_j\ell_j=O(\ell\log\rho)$.
Since the number of runs of $S_i$ in the concatenation is at most its total number of runs within the classes crossed by $h_i$, the total is $O(q+\ell\sqrt k\log(q/k))$.
\end{proof}

\begin{lemma}\label{lem:conf}
If $G$ is a UDG, then $t=O(r^2)$ and $\mathbb{E}\bigl[\sum_Cm_C\bigr]=O(sr)$.
\end{lemma}
\begin{proof}
The classes are the distinct traces $R_y\cap A$, $y\in X$, which are traces of closed unit disks on $p(A)$; hence $t=O(r^2)$.
For a sample $A'$ let $t(A')$ be the number of distinct traces $R_y\cap A'$, $y\in X$.
A vertex $a\in A$ separates no class, since the vertices of a class agree on~$a$.
For $a\in X\setminus A$, adding $a$ to $A$ splits exactly the classes $C$ with $a\in\Conf(C)$, each into two, because $a\in N[y]$ if and only if $y\in N[a]$.
Hence $\sum_Cm_C=\sum_{a\in X\setminus A}\bigl(t(A\cup\{a\})-t(A)\bigr)$, which is $0$ if $r=s$, so let $r<s$.
If $A$ is a uniform $r$-subset of $X$ and $a$ is uniform in $X\setminus A$, then $A'=A\cup\{a\}$ is a uniform $(r+1)$-subset and $a$ is uniform in $A'$, so
\[
\mathbb{E}\Bigl[\sum_Cm_C\Bigr]=(s-r)\,\mathbb{E}\bigl[t(A')-t(A'\setminus\{a\})\bigr]
=\frac{s-r}{r+1}\,\mathbb{E}\Bigl[\sum_{a\in A'}\bigl(t(A')-t(A'\setminus\{a\})\bigr)\Bigr].
\]
The inner sum counts the pairs of distinct traces on $A'$ that differ in exactly one element, that is, the edges of the one-inclusion graph of the family of traces on $A'$.
This family has VC-dimension at most $3$, since closed unit disks do, so by Haussler, Littlestone, and Warmuth~\cite{HausslerLW94} it has at most $3\,t(A')=O(r^2)$ edges.
Hence $\mathbb{E}[\sum_Cm_C]=O(sr)$.
\end{proof}

\begin{lemma}\label{lem:snetwork}
For every graph, the sampled network $\mathcal{D}_A$ is a network of $X$ of size $O(s^2\log s)$, built in $O(s^{7/3}\log^3s)$ time.
If $G$ is a UDG, then $\mathbb{E}|\mathcal{D}_A|=O(s^{4/3}\log^{2.5}s)$.
\end{lemma}
\begin{proof}
The traces $R_y\cap A$, the classes, and, through the counts $|N[a]\cap C|$, the sets $\Out(C)$ and $\Conf(C)$ take $O(s^2)$ time with the adjacency matrix.
The tree for $\pi'$ takes $O(ts^{4/3}\log^3s)$ time and those for the $\pi'_C$ take $O(\sum_C|C|\,m_C^{4/3}\log^3s)=O(s^{7/3}\log^3s)$; the runs then take $O(s^2)$ time.
Up to the factor $\log s$ of the segment trees, the size of $\mathcal{D}_A$ is $O(s+\sum_C\runs_{\pi'}(\Out(C))+\sum_Cm_C+\sum_C\sum_{y\in C}\runs_{\pi'_C}(\Conf(C)\setminus N[y]))$, which is $O(s^2)$ on every graph.

Let $G$ be a UDG.
Since $\Out(C)$ differs from $X\setminus N[y_C]$ by at most $m_C$ elements, $\runs_{\pi'}(\Out(C))\le\runs_{\pi'}(R_{y_C})+1+m_C$.
By \cref{lem:runs} with $B=X$ and the sets $R_y$, $y\in Y_0$, these runs sum to at most $t$ plus the length of $\pi'$.
By \cref{lem:preorder}, this length is at most $12$ times the weight of a minimum spanning tree, which is $O(s+t\sqrt s)$ by \cref{lem:packing} with ground set $Y_0$.
Similarly, since the length of an ordering is at most twice its number of runs, $\sum_{y\in C}\runs_{\pi'_C}(\Conf(C)\setminus N[y])\le2|C|+O(\mathrm{OPT}_C)$, where $\mathrm{OPT}_C$ is the minimum of $\sum_{y\in C}\runs(N[y]\cap\Conf(C))$ over all orderings of $\Conf(C)$.

Assume the event of \cref{lem:close}, and for a class $C$ split $\Conf(C)$ into $B_1=\Conf(C)\cap N[y_C]$ and $B_2=\Conf(C)\setminus N[y_C]$.
For $y\in C$, both $B_1\setminus N[y]\subseteq R_{y_C}\setminus R_y$ and $N[y]\cap B_2\subseteq R_y\setminus R_{y_C}$ have fewer than $k$ elements, and $N[y]\cap B_1$ is the complement of the first in $B_1$.
Ordering $B_1$ and then $B_2$ by \cref{lem:shallow} shows that $\mathrm{OPT}_C=O(|C|\sqrt k\log s+m_C)$.
Summing over the classes, with $\sum_C|C|=s$ and $k=O(s^{2/3}\log s)$, gives $O(s^{4/3}\log^{1.5}s+\sum_Cm_C)$.
The event of \cref{lem:close} fails with probability at most $1/(2s)$, and then the size is $O(s^2\log s)$.
The tree for $\pi'_C$ fails with probability $O(\log m_C/m_C)$, and then the part of class $C$ has size $O(|C|\,m_C\log s)$; similarly for~$\pi'$.
These failures add $O(s\log^2s)$ in expectation, so $\mathbb{E}|\mathcal{D}_A|=O((s+r^2\sqrt s+\mathbb{E}[\sum_Cm_C]+s^{4/3}\log^{1.5}s)\log s)$, which is $O(s^{4/3}\log^{2.5}s)$ by \cref{lem:conf}.
\end{proof}

\subsection{Sampling Anchors}

Consider this algorithm, with a constant parameter $\lambda\ge1$.
Apply \cref{thm:approx}, and stop if it reports that $G$ is not a UDG; otherwise let $\hat K$ be the clique it returns.
For $i=1,2,\dots$: choose $c_i\in V$ uniformly at random and, independently, a sample $A_i$ as above, build the sampled network (any network if $\deg(c_i)=1$), and apply \cref{lem:anchor} at $c_i$ with $Z=N(c_i)$.
If $\deg(c_i)=0$, the clique is $\{c_i\}$.
If \cref{lem:anchor} returns a certificate, report that $G$ is not a UDG and stop.
Otherwise, if the returned clique is larger than $\hat K$, replace $\hat K$ by it.
Stop and return $\hat K$ as soon as $i\ge\lambda n\ln n/|\hat K|$.
By \cref{lem:anchor,lem:snetwork}, an iteration with $c_i=c$ takes $O((\deg(c)+1)^3\cdot n^{o(1)})$ time, and $O((\deg(c)+1)^{7/3}\cdot n^{o(1)})$ expected time on UDGs.

\begin{theorem}\label{thm:sample}
For every graph $G$ and constant $\lambda\ge1$, the algorithm above satisfies:
\begin{enumerate}
\item If it reports that $G$ is not a UDG, this is correct; otherwise it returns a clique.
\item It returns a non-maximum clique with probability at most $n^{-\lambda}$.
\item It stops within $25\lambda n\ln n/\omega+1$ iterations, in $O((m+n\omega^2)\cdot n^{o(1)})=O(n^{3+o(1)})$ time.
\item If $G$ is a UDG, the expected time is $O(n\omega^{4/3}\cdot n^{o(1)})=O(n^{7/3+o(1)})$.
\end{enumerate}
\end{theorem}
\begin{proof}
The certificates of \cref{thm:approx,lem:anchor} are correct for every sample, so part~1 holds.
For part~2, fix a maximum clique $K^*$ and let $i_0=\lceil \lambda n\ln n/\omega\rceil$.
Since $|\hat K|\le\omega$ at all times, the stopping condition cannot hold before iteration $i_0$.
If some $c_i$ with $i\le i_0$ lies in $K^*$, then either the algorithm stops earlier with a certificate, or the clique returned at $c_i$ has size $\omega$, by \cref{lem:anchor} since $K^*$ meets $N(c_i)$ unless $K^*=\{c_i\}$, and the final $\hat K$ is maximum.
So a non-maximum clique is returned only if $c_1,\dots,c_{i_0}$ all miss $K^*$, which has probability $(1-\omega/n)^{i_0}\le e^{-\omega i_0/n}\le n^{-\lambda}$.

For part~3, the clique returned by \cref{thm:approx} has at least $(\Delta+1)/25$ vertices and $\hat K$ never shrinks, so there are at most $25\lambda n\ln n/(\Delta+1)+1$ iterations, and $\omega\le\Delta+1$.
Each iteration takes $O((\Delta+1)^3\cdot n^{o(1)})$ time, so with the $O(n+m)$ time of \cref{thm:approx} the total is $O(m+n(\Delta+1)^2\cdot n^{o(1)})$, as $\lambda$ is constant; this gives the bound since $\Delta+1\le25\omega$.

For part~4, whether iteration $i$ takes place depends only on the earlier iterations, and its random choices are independent of them, so it contributes $O(\omega^{7/3}\cdot n^{o(1)})$ to the expected time, as $\deg(c_i)\le\Delta<6\omega$ (\cref{sec:prelim}).
The bound follows from the number of iterations in part~3 and from $m<3n\omega$.
\end{proof}

\bibliography{refs}

\section*{AI Statement}
This paper was prepared with substantial help from the AI assistants Claude (Anthropic) and ChatGPT (OpenAI).
They took part in developing the algorithms and proofs, checking the references, drawing the figures, and writing the text.
The authors checked all results and are responsible for the content.

\end{document}